\documentclass[twocolumn,twocolappendix]{aastex701}

\usepackage{graphicx}
\usepackage{amsmath}

\usepackage{float}
\usepackage{nicefrac}
\usepackage[normalem]{ulem}
\usepackage{xcolor,soul}
\usepackage{hyperref}
\usepackage{cancel}
\usepackage{makecell}
\usepackage{adjustbox}
\usepackage{booktabs}
\usepackage{array}
\newcommand{\ts}[1]{\textcolor{black}{#1}}
\newcommand{\tsr}[1]{}

\begin{document}

\title{Past AGN Activity of Sgr~A$^\star$ and Its Dynamical Impact on the Central Molecular Zone}
\author[orcid=0000-0002-8874-7197,sname='Alam']{Toushif Alam}
\affiliation{Department of Space, Planetary, Astronomical Sciences \& Engineering, Indian Institute of Technology Kanpur}
\email{toushif22@iitk.ac.in} 
\email[show]{putoushif37@gmail.com}  

\author[orcid=0000-0003-3657-0200,sname='Kataria']{Sandeep Kumar Kataria}
\affiliation{Department of Space, Planetary, Astronomical Sciences \& Engineering, Indian Institute of Technology Kanpur}
\email{skkataria@iitk.ac.in}
\email[show]{skkataria.iit@gmail.com}

\begin{abstract}

The Central Molecular Zone (CMZ) of the Milky Way is a dense and structured molecular reservoir shaped by bar-driven inflow, orbital dynamics, self-gravity, cooling, and stellar feedback. Evidence from X-ray echoes and large-scale Galactic-center outflows indicates that Sgr~A$^\star$ was substantially more active in the past, raising the possibility that a nuclear outburst could leave a dynamical imprint on an established CMZ. We investigate this possibility with 3D hydrodynamical \textsc{arepo} simulations \ts{including gas self-gravity and radiative cooling, excluding star formation, stellar feedback or magnetic fields} by following the response of a CMZ-like gas ring to finite-duration Sgr~A$^\star$ activity. In the fiducial 1~Myr episode, the ring develops a pronounced eccentricity, reaching $e=0.63$--$0.65$ and remaining near $e=0.6$ for several Myr after the outburst. The no-feedback control also reaches a transient eccentricity of $e\simeq0.4$ before declining toward $e\simeq0.2$--$0.3$, showing that the outburst enhances and prolongs, rather than creates, the eccentric response. The feedback drives radial redistribution and vertical thickening, with the characteristic ring radius expanding from $\sim115$--$120$~pc to $\sim145$--$150$~pc and the vertical extent increasing to $z_{68}\sim40$~pc before cooling re-concentrates the gas toward the midplane. The longitude mass asymmetry reaches $A_\ell\simeq1.7$--$1.9$, while the dense ring remains weakly tilted. Synthetic $\ell-v_{\rm LSR}$ maps become broader and more asymmetric following the outburst, with additional curved structures extending over a wider range of line-of-sight velocity. Across the parameter range explored, feedback strength, duration and geometry all affect the late-time morphology, while long $5$--$10$~Myr episodes disrupt the coherent ring. A short nuclear outburst can therefore provide an additional dynamical perturbation to an established CMZ, complementing the processes that shape and maintain the CMZ.

\end{abstract}



\section{Introduction}
\label{sec:introduction}

\subsection{Past activity of Sgr~A$^\star$}

The supermassive black hole Sgr~A$^\star$ resides at the center of the Milky Way \citep{balick1974intense,ghez1998high}. Stellar orbit measurements with the Keck telescopes give it a mass of $\sim4\times10^6\,M_\odot$ \citep{ghez2008measuring,boehle2016improved}, while recent observations with the GRAVITY instrument give $(4.297 \pm 0.012)\times10^6\,M_\odot$ and a distance of $8277\pm9$ pc from the Sun \citep{GRAVITY2021,GRAVITY2022,GRAVITY2023}. Sgr A$^\star$ is currently in a relatively quiescent state, with a bolometric luminosity near $10^{36}\ {\rm erg\,s^{-1}}$ \citep{eht2022first} and correspondingly faint X-ray emission \citep{Baganoff2003}. However, the black hole has not always been this dim. Hard X-ray emission from the Sgr~B, Sgr~B2 and Sgr~C clouds is interpreted as reflected light from a flare with inferred \ts{maximum} X-ray luminosities of $\sim10^{39}\ {\rm erg\,s^{-1}}$, representing an enhancement of $\sim10^5$--$10^6$ over the present quiescent X-ray output, \tsr{a few hundred years ago} \ts{over past hundreds of years} \citep[][\ts{and references therein}]{sunyaev1998, revnivtsev2004hard, ryu2013x, chuard2018, stel2025}. On much longer timescales and larger scales, the $\gamma$-ray Fermi bubbles and associated X-ray structures point to an energetic event in the last few Myr \citep{su2010,ponti2019nature,predehl2020a}. Bubble models driven by Sgr~A$^\star$ typically require an active phase of about 1~Myr \citep{Zubovas2011,Zubo2012,Guo2012}, although supernovae and tidal disruption events have also been proposed \citep{Chen2011}. The different observations probe different timescales, so the detailed activity history between these episodes remains uncertain. Together, these observations motivate a picture in which Sgr~A$^\star$ has experienced periods of substantially greater activity than its present state.

The Galactic Center (GC) also contains prominent non-thermal and filamentary structures associated with energetic activity. The MeerKAT mosaic \ts{at 1.28 GHz} reveals a population of non-thermal filaments in the GC \citep{heywood2022}, while magnetised, ionised gas can also produce filamentary structures through its own evolution \citep{crowe2026mhd}. Filamentary structures associated with shocks and outflows are also observed in AGN-hosting systems \citep{alam2025origin}. These structures provide additional context for the interaction between energetic nuclear activity and a multiphase medium, although they do not by themselves establish a direct connection between a past Sgr~A$^\star$ outburst and the present-day CMZ.

\subsection{The observational view of the CMZ}

The Central Molecular Zone (CMZ) is the dense molecular reservoir around Sgr~A$^\star$, extending over roughly the central $\sim200$~pc and containing $\sim5\times10^7$--$10^8\,M_\odot$ of gas \citep{morris1996,Launhardt2002,molinari2011,Henshaw2023, Battersby2025}. The CMZ is commonly described as a molecular ring, but its observed distribution is strongly non-uniform, with prominent molecular clouds and coherent streams \citep{molinari2011,Henshaw2016}. \citet{molinari2011} identified a cold, dense component with characteristic dimensions of about $100\times60$~pc and described it as a twisted elliptical ring associated with the $x_2$ orbital family of the barred Galactic potential. This corresponds to a geometric eccentricity $e=(1-b^2/a^2)^{1/2}\simeq0.8$. Subsequent molecular-line studies resolved the CMZ into streams and clouds that cannot be described by a single closed elliptical orbit \citep{kruijssen2015dynamical,Henshaw2016}, while recent observations place the main structure at characteristic radii of roughly 100--120~pc \citep{sofue2025}. \tsr{The 3D-CMZ observations further show that the molecular gas has a complex three-dimensional structure} \ts{Recent studies of archival observational data further reveal a complex 3D structure of the molecular gas}, including a twisted and inclined distribution \citep{Battersby2025,battersby20253d,walker20253d,lipman20263d}.

The longitude--velocity ($\ell$--$v$) distribution provides an additional constraint by combining the projected position and line-of-sight velocity of the molecular gas. The classic CO parallelogram has long been used to constrain the orbital and dynamical state of the CMZ \citep{Binney1991,Dame2001}. \tsr{We use a reprocessed Nobeyama $^{12}$CO dataset as an observational reference for the simulated $\ell$--$v$ distributions; its construction is described in Appendix~B}.

The CMZ also exhibits a pronounced mass asymmetry in longitude. About three quarters of its molecular emission lies at positive longitude, an asymmetry that can arise naturally from unsteady gas flow in a barred potential \citep{sormani2018}. More recently, \citet{Battersby2025} found that approximately 70--75\% of the dense CMZ gas lies at positive longitude after foreground and background subtraction, corresponding to a positive-to-negative longitude mass ratio of $\sim2.3$--$3.0$. \tsr{This provides a useful observational constraint for our corresponding simulation diagnostic, although the comparison is not strictly one-to-one because our measurement is based on simulated gas mass rather than molecular-line emission.}

\subsection{CMZ evolution and the role of Sgr~A$^\star$ activity}

The present-day CMZ is expected to result from several coupled physical processes. The Galactic bar can channel gas from kiloparsec scales into the central region, while orbital dynamics, self-gravity, cooling, star formation and stellar feedback regulate its subsequent evolution \citep{shlosman1989bars,hopkins2012dynamical,sormani2019,hopkins2020,su2024,kataria2024,uttam2026env}. In particular, simulations including self-gravity, star formation and supernova feedback find that the bar can drive an inflow of order $\sim1\,M_\odot\,{\rm yr}^{-1}$ into the CMZ, while stellar feedback can drive a smaller nuclear inflow of order $\sim0.03\,M_\odot\,{\rm yr}^{-1}$ towards the circumnuclear disc \citep{sormani2019,sormani2020,tress2020}. Accretion from the bar can also contribute to the vertical tilt of the CMZ \citep{tress2020}, while orbital dynamics, turbulence and gravitational instability provide additional structure \citep{kruijssen2015dynamical,krumholz2017dynamical}. These studies establish the CMZ as a structure shaped by several processes rather than a single mechanism.

Episodic activity from Sgr~A$^\star$ provides a different type of perturbation. \citet{Zubovas2011,Zubo2012} studied Sgr~A$^\star$ outflows on Galactic scales, while \citet{Zubovas2015} considered an outflow propagating through an initially gaseous nuclear disc. Their simulations showed that an outflow can compress the gas into a narrow ring, produce an asymmetric distribution through outflow-driven instabilities, and trigger fragmentation and star formation. Asymmetric CMZ-scale outflows were also explored by \citet{mou2023asymmetric}. These studies demonstrate that nuclear activity can substantially modify the surrounding gas, but they do not address the response of a CMZ-like ring that has already formed and reached a dynamically evolved state. Whether a finite outburst can leave a lasting dynamical imprint on such an established ring is the question we address here.

We use three-dimensional hydrodynamical simulations with \textsc{arepo} \citep{Wein2020}. We start from a pre-evolved, self-gravitating gas ring in a fixed Galactic potential and follow its response to a finite-duration nuclear outburst, exploring how the resulting morphology depends on the feedback properties. We quantify the response through the ring structure, radius and eccentricity, vertical thickness and inclination, longitudinal mass asymmetry, and synthetic $\ell$--$v$ distributions. We explore the dependence on feedback strength (combined Eddington ratio and coupling efficiency), duration, injection geometry and cooling, and test the robustness of the response to changes in the gravitational softening, potential and initial ring radius. We do not model how the CMZ forms. The aim is to isolate what an episodic outburst adds to a ring that already exists.

The remainder of this paper is organized as follows. Section~\ref{sec:sim_methods} describes the numerical methods, initial conditions, Galactic potential and feedback implementation. Section~\ref{sec:results} presents the simulation results and their comparison with observational constraints. Section~\ref{sec:discussion} discusses their physical interpretation, comparison with previous studies and limitations. Section~\ref{sec:conclusion} summarizes the main conclusions.


\section{Simulation Methods}
\label{sec:sim_methods}

We perform three-dimensional hydrodynamical simulations with the moving-mesh code \textsc{arepo} \citep{Wein2020}. The simulations are non-magnetised and include gas self-gravity, primordial H/He radiative cooling \citep{katz1996cosmological,Wein2020}, a fixed Galactic potential, and a custom Sgr~A$^\star$ feedback prescription. The simulations evolve a rotating CMZ-like gas ring through an initial relaxation and cooling phase, followed by feedback in the AGN runs. Star formation and stellar feedback are switched off to isolate the dynamical response to the imposed nuclear outburst and are left for future investigation.

\subsection{Numerical setup and initial gas ring}
\label{subsec:numerics}

The simulations are evolved in a cubic box of side length $1$~kpc with non-periodic boundaries. Gas cells are split and merged around a reference mass of $374\,M_\odot$. Production runs use Plummer-equivalent softenings of 2~pc for the gas cells and black-hole particle; tests with 1 and 0.5~pc are presented in Appendix~\ref{app:softening_tests}. The integration parameters are $\mathrm{ErrTolTheta}=0.4$, $\mathrm{ErrTolForceAcc}=10^{-4}$, $\mathrm{ErrTolIntAccuracy}=0.003$, and $\mathrm{CourantFac}=0.2$, with $10^{-12}\leq\Delta t\leq2\times10^{-4}$ in code units. A typical production run contains $\sim2.7\times10^5$ gas cells.

We embed a CMZ-like ring with total gas mass $M_{\rm gas}=10^8\,M_\odot$ within $R\lesssim200$~pc, at the upper end of observational CMZ estimates and consistent with previous Sgr~A$^\star$--CMZ simulations \citep{Zubovas2015,sormani2019,bally2026cmz}. The calculation is therefore a dynamical experiment on a CMZ-scale gas reservoir rather than a direct reconstruction of the present molecular mass budget.

The ring is initialized with a Gaussian radial surface-density profile,
$\Sigma(R)\propto\exp[-(R-R_{\rm ring})^2/(2\sigma_R^2)]$,
centered at $R_{\rm ring}=100$~pc with $\sigma_R=40$~pc and truncated between $R_{\rm in}=5$~pc and $R_{\rm out}=200$~pc. The fiducial value of $R_{\rm ring}=100$~pc is motivated by the $\sim100$~pc elliptical CMZ ring identified from Herschel observations by \citet{molinari2011}. More recent studies place the main molecular structure at characteristic radii of roughly 100--120~pc \citep{sormani2020,sofue2025}. We therefore allow the ring to evolve dynamically rather than imposing its final size; the dependence on the initial radius is examined separately in Appendix~\ref{app:ring_radius}. A central cavity is imposed by multiplying the radial profile by the smooth cutoff factor
$C(R)=1-\exp[-(R/R_{\rm cav})^2]$,
with $R_{\rm cav}=25$~pc. This suppresses gas very close to Sgr~A$^\star$ and avoids an initially filled central disc. 

The vertical structure is constructed using an approximate hydrostatic scale height, $H(R)\simeq c_sR/v_{\rm circ}(R)$, giving
$\rho(R,z)\propto\Sigma(R)\exp[-z^2/(2H(R)^2)]$, where $c_s$ is sound speed and $v_{\rm circ}$ is circular velocity.
Gaussian radial and vertical profiles are commonly used in idealized gas-disc models \citep{kim2011nuclear,Baruteau2016}, while the adopted vertical structure is also consistent with observational models of the CMZ \citep{ferriere2007spatial}.

To break exact axisymmetry while keeping the initial distribution smooth, we impose a mild $m=1$ perturbation,
$\Sigma(R,\phi)\propto\Sigma(R)[1+0.05\cos\phi]$,
and apply $x\rightarrow1.05x$ and $y\rightarrow0.95y$. The coordinate stretch gives $b/a=0.905$, or $e\simeq0.43$ initially. The ring then relaxes to $e\simeq0.18$ within 10~Myr. The initial perturbation therefore seeds a controlled departure from exact axisymmetry without setting the final morphology.

The ring is sampled from a close-packed three-dimensional mesh with equal initial cell masses and initialized in approximately circular rotation, $v_\phi=v_{\rm circ}$. Random velocity components of 4~km\,s$^{-1}$ in the plane and 2~km\,s$^{-1}$ vertically are added, using the same random seed in all runs.

The gas follows an adiabatic equation of state with \(\gamma=5/3\). The initial temperature is \(T_{\rm disk}=10^4\)~K, corresponding to a \(c_s \sim 12~\mathrm{km\,s^{-1}}\) for a mean molecular weight \(\mu=0.6\). This gives a characteristic initial scale height of up to \(\sim 15\)~pc. A temperature floor of 3000~K is adopted. The warm initial conditions are consistent with previous simulations of Sgr~A$^\star$--CMZ interaction \citep{Zubovas2015}.

A low-density rotating ambient medium fills the larger box, constructed with cells 100 times lighter than the ring cells and with overlapping cells removed. The ambient gas has $T_{\rm bg}=2\times10^6$~K, a total mass of $5\times10^4\,{\rm M_\odot}$, and an azimuthal velocity equal to one quarter of the circular speed. It therefore provides a dilute, pressure-supported environment with which the feedback-driven outflow can interact without significantly affecting the CMZ mass budget.

The initial ring cells have $m_{\rm gas}\simeq256.5\,M_\odot$. After relaxation, the median cell mass is $363.5\,M_\odot$ with a median effective cell radius of $1.45$~pc, corresponding to few-pc spatial resolution.

The gas should be interpreted as a warm dynamical tracer of the CMZ mass distribution rather than a resolved molecular-cloud model. The cooling prescription contains primordial H/He but no metals, dust, or molecular chemistry, and cooling is inefficient below $\sim10^4$~K. The model therefore does not resolve the observed cloud hierarchy or molecular chemistry. When we compare the simulations with molecular-line observations, we compare the projected gas mass distribution rather than molecular-line emissivity.

\subsection{Galactic potential and pre-feedback evolution}
\label{subsec:potential}

The external Galactic potential consists of a spherical softened isothermal-like background, the central black hole, and a localized non-axisymmetric $m=2$ perturbation on $\sim150$~pc scales. The spherical component encloses $4.55\times10^9\,M_\odot$ at 1~kpc and gives $v_{\rm circ}\simeq140~{\rm km\,s^{-1}}$ in the CMZ region. The black hole has $M_{\rm BH}=4.3\times10^6\,M_\odot$ and a 10~pc softening in the analytical potential\ts{, adopted to regularise the central force on scales smaller than the characteristic CMZ ring radius}. The localized quadrupole is static, has zero pattern speed, and has a maximum torque parameter $Q_T\leq0.009$. Its parameters are $\epsilon_{\rm bar}=0.15$, $R_{\rm bar}=150$~pc, and $V_{\rm bar}^2=1600~({\rm km\,s^{-1}})^2$. It is used only as a controlled representation of the non-axisymmetric inner Galactic potential and does not reproduce the full Galactic bar or its resonant orbital structure \citep{sormani2018,li2023nested,fiteni2026a}. Its direct effect on a cold 100~pc ring is only $\sim0.5$~pc, corresponding to $e\simeq0.10$--0.15 (Appendix~\ref{app:potential}).

The CMZ is evolved in successive stages \ts{in simulation}. Stage $R_0$ evolves the initial ring \ts{from $t=0$ to} $10$~Myr without self-gravity or cooling in the fixed external potential. \ts{From this relaxed state, stage} $R_1$ then adds gas self-gravity while \ts{stage} $R_2$ additionally includes radiative cooling. The \ts{AGN-}feedback runs \ts{($R_3$ stage)} and no-feedback control \ts{(\texttt{Control} stage)} start from the end of $R_2$ at $t=21.52$~Myr, providing the pre-feedback state. 

During $R_0$--$R_2$ stages, the Jeans-stability criterion is not imposed, allowing the gas to evolve freely and develop the structured pre-feedback state. It is enabled during the feedback phase and in the corresponding control run through \texttt{ENFORCE\_JEANS\_STABILITY\_OF\_CELLS}, which applies an adaptive temperature floor and can therefore provide additional pressure support when the Jeans length approaches the cell scale.
Hence, we interpret the feedback calculations mainly on resolved CMZ scales and do not treat the suppression of unresolved fragmentation as a physical prediction. Earlier feedback calculations without this criterion dispersed nearly all of the gas and are not used as production models.

The simulations are evolved in the internal code units of \textsc{arepo}, for which $1\,t_{\rm code}\simeq0.978$~Gyr. 
\ts{All the simulation stages and their corresponding time intervals are summarised in Table~\ref{tab:simulation_summary}.
}

\begin{table}[htpb]
\scriptsize
\setlength{\tabcolsep}{2pt}
\centering
\caption{Simulation stages. $R_0$ is the external-potential relaxation, \ts{evolved from $t=0$ to $10$~Myr. The separate $R_1$ and $R_2$ stages start from the end of $R_0$;} $R_1$ tests gas self-gravity, and $R_2$ includes \ts{self-gravity and} radiative cooling to define the pre-feedback CMZ state. The \ts{AGN} feedback runs \ts{($R_3$ stage)} and no-feedback control start from the end of $R_2$ at 21.52~Myr. The Jeans floor denotes the enforcement of the adopted Jeans-stability criterion during the feedback runs. \ts{Here SG and JF denotes self-gravity and Jeans floor respectively.}}
\label{tab:simulation_summary}

\begin{tabular}{|l|l|l|l|l|l|l|}
\hline
\ts{Stage} & \ts{SG} & Cooling & \ts{JF} & AGN & \ts{Time (Myr)} & Role \\
\hline
\hline
$R_0$ & No & No & No & No & \ts{0--10} & Relaxation \\
$R_1$ & Yes & No & No & No & \ts{10--21.5} & Self-gravity test \\
$R_2$ & Yes & Yes & No & No & \ts{10--21.5} & Pre-feedback state \\
$R_3$ & Yes & Yes/No & Yes & Yes & \ts{21.5--29.2} & Feedback suite \\
\texttt{Control} & Yes & Yes & Yes & No & \ts{21.5--29.2} & No-feedback state \\
\hline
\end{tabular}

\end{table}

\subsection{Black-hole model and AGN feedback prescription}
\label{subsec:bh_feedback}

Sgr~A$^\star$ is represented by a fixed collisionless particle of mass $M_{\rm BH}=4.3\times10^6\,M_\odot$ located at the minimum of the adopted Galactic potential. The unresolved accretion flow is not modeled explicitly. Instead, the feedback power coupled to the surrounding gas is parameterized as $L_{\rm feed}=\epsilon_f\lambda_{\rm Edd}L_{\rm Edd}$, where $\lambda_{\rm Edd}$ is the adopted Eddington ratio, $\epsilon_f$ is the feedback coupling efficiency, and $L_{\rm Edd}=1.3\times10^{38}(M_{\rm BH}/M_\odot)\,{\rm erg\,s^{-1}}$. Coupling efficiencies of approximately 0.05 and 0.15 are commonly adopted in numerical AGN-feedback models \citep{Matteo2005Nature,booth2009}; we explore $\epsilon_f=0.15$ and 0.30 and 1.0 in the extreme test.

A dedicated feedback routine is called at each synchronisation step $\Delta t$ while the feedback module is active. The total feedback energy injected during a timestep is $\Delta E_{\rm tot}=L_{\rm feed}\Delta t$. This energy is distributed among gas cells within a spherical region of radius $R_{\rm fb}=30$~pc centered on the black hole.

The adopted radius is a numerical coupling scale rather than the physical sphere of influence of Sgr~A$^\star$; comparable GC feedback calculations have used injection regions on scales of order 10~pc \citep{mou2023asymmetric}, while energetic structures are observed on similar inner-GC scales \citep{ponti2019nature,heywood2022}. The radial weighting is $w_i=\max[1-(r_i/R_{\rm fb})^2,0]$, and the mass-weighted fraction assigned to cell $i$ is $f_i=m_iw_i/\sum_jm_jw_j$. This provides a smooth, centrally concentrated, compact-support deposition kernel similar in spirit to spatially weighted prescriptions used in previous black-hole feedback implementations \citep{Liu2016,Zubovas2016}.

The injected energy is divided equally between thermal and kinetic components, $\Delta E_{\rm therm}=\Delta E_{\rm kin}=\Delta E_{\rm tot}/2$. The thermal component is deposited by increasing the specific internal energy of each cell by $\Delta u_i=\Delta E_{\rm therm}f_i/m_i$. The kinetic component is implemented as a radial velocity kick, with the energy assigned to cell $i$ given by $\Delta E_{{\rm kin},i}=\Delta E_{\rm kin}f_i$ and the corresponding velocity increment $\Delta v_i=(2\Delta E_{{\rm kin},i}/m_i)^{1/2}$, applied in the radial direction from the black hole. In the code, the thermal increment is added to both the internal and total energy of the cell, while the kinetic component is applied through the velocity update. The equal thermal--kinetic partition is a controlled phenomenological choice that allows heating and mechanical acceleration to act simultaneously and is consistent with hybrid thermal--kinetic implementations used in numerical feedback models \citep{weinberger2017simulating,Su2021,huvsko2026hybrid}. A small inner radial cut is imposed in code units to avoid numerical divergence at the exact center.

We also explore an alternative bipolar geometry in which the radial kernel is multiplied by an angular weighting $w_z=|z/r|^2=\cos^2\theta$, giving a total cell weight $w_i=w_r(r_i)w_z(r_i)$. This preferentially weights injection away from the Galactic midplane and provides a simple phenomenological representation of bipolar nuclear energy and momentum injection. Similar angular weighting schemes have been used in previous feedback implementations \citep{Bourne2017,Yao2021,Su2021}. The bipolar calculation is used as a geometry-sensitivity test rather than as a self-consistent model of the unresolved accretion flow or jet-launching region.

\ts{We have performed a series of feedback simulations in $R_3$ stage, labelled nP3--nP14, with each identifier corresponding to a distinct model configuration. The parameters and variations explored in these runs are summarised in Table~\ref{tab:agn_runs_summary}.}
For the fiducial nP6 model, $\lambda_{\rm Edd}=0.3$ and $\epsilon_f=0.3$ give $L_{\rm feed}\simeq5.0\times10^{43}\,{\rm erg\,s^{-1}}$. Over a 1~Myr feedback episode, the nominal injected energy is $E_{\rm feed}=L_{\rm feed}t_{\rm fb}\simeq1.6\times10^{57}$~erg, equally divided between the thermal and kinetic channels, with $E_{\rm therm}=E_{\rm kin}\simeq7.9\times10^{56}$~erg. This is the nominal injected budget within the 30~pc coupling region; the subsequent response of the CMZ depends on how this energy and momentum are redistributed by hydrodynamics, cooling, and gravitational evolution.

The models vary the Eddington ratio, coupling efficiency, feedback duration, cooling, feedback geometry, and gravitational softening. The $nP12$ calculation provides an extreme Eddington-ratio-unity, maximal-coupling test, while $nP13$ and $nP14$ probe much longer feedback durations.

\begin{table*}[ht]
\centering
\caption{Feedback runs\ts{, labelled nP3--nP14: Each identifier corresponding to distinct simulation model configuration}. All models use $M_{\rm BH}=4.3\times10^6\,M_\odot$ and $R_{\rm fb}=30$~pc. Here, $\lambda_{\rm Edd}$ is the Eddington ratio, $\epsilon_{\rm f}$ is the feedback coupling efficiency, $t_{\rm fb}$ is the feedback duration, $\epsilon_{\rm soft}$ is the gravitational softening length of the gas and black-hole particle, and $E_{\rm feed}$ is the total injected feedback-energy budget. ``Central'' and ``Bipolar'' denote feedback geometries. The $nP12$ calculation provides an Eddington-ratio-unity, maximal-coupling test, while $nP13$ and $nP14$ probe substantially longer feedback durations.
}
\label{tab:agn_runs_summary}
\begin{tabular}{|c|c|c|c|c|c|c|c|c|c|}
\hline
Run ID & $\lambda_{\rm Edd}$ & $\epsilon_{\rm f}$ & $t_{\rm fb}$ (Myr) & Cooling & Geometry & $\epsilon_{\rm soft}$ (pc) & $E_{\rm feed}$ (erg) \\ 
\hline
\hline
$nP3$ & 0.1 & 0.15 & 1.0 & On & Central & 2.0 & $2.6\times10^{56}$ \\
$nP4$ & 0.3 & 0.15 & 1.0 & On & Central & 2.0 & $7.9\times10^{56}$ \\
$nP5$ & 0.1 & 0.30 & 1.0 & On & Central & 2.0 & $5.3\times10^{56}$ \\
$nP6$ & 0.3 & 0.30 & 1.0 & On & Central & 2.0 & $1.6\times10^{57}$ \\
$nP7$ & 0.3 & 0.30 & 0.5 & On & Central & 2.0 & $7.9\times10^{56}$ \\
$nP8$ & 0.3 & 0.30 & 2.0 & On & Central & 2.0 & $3.2\times10^{57}$ \\
$nP9_{\rm nocl}$ & 0.3 & 0.30 & 2.0 & Off & Central & 2.0 & $3.2\times10^{57}$ \\
$nP6_{\rm bip}$ & 0.3 & 0.30 & 1.0 & On & Bipolar & 2.0 & $1.6\times10^{57}$ \\
$nP10$ & 0.3 & 0.30 & 1.0 & On & Central & 1.0 & $1.6\times10^{57}$ \\
$nP11$ & 0.3 & 0.30 & 1.0 & On & Central & 0.5 & $1.6\times10^{57}$ \\
$nP12$ & 1.0 & 1.00 & 1.0 & On & Central & 2.0 & $1.8\times10^{58}$ \\
$nP13$ & 0.3 & 0.30 & 5.0 & On & Central & 2.0 & $7.9\times10^{57}$ \\
$nP14$ & 0.3 & 0.30 & 10.0 & On & Central & 2.0 & $1.6\times10^{58}$ \\
\hline
\end{tabular}
\end{table*}

\subsection{\ts{Nobeyama \texorpdfstring{$^{12}$CO}{12CO} Longitude--Velocity Data}}
\label{subsec:nobeyama12co}

For comparison with the simulated longitude--velocity structure, we use the $^{12}$CO data obtained with the Nobeyama 45-m telescope \citep{oka1998large,tokuyama2019high}. The Nobeyama GC survey provides molecular-line observations of the inner Galactic plane and has been used to study the molecular gas kinematics and rotation of the GC \citep[e.g.][]{sofue2013rotation,sofue2025}. For the synthetic $\ell-v_{\rm LSR}$ projections, we place the observer at a Galactocentric distance of $R_\odot=8.2$~kpc in the simulation midplane, with the simulation $x$--$y$ plane identified with the Galactic plane. For each gas cell, the Galactic longitude and latitude are obtained from its line-of-sight position relative to the observer. A small angular offset of $(\ell_{\rm SgrA^\star},b_{\rm SgrA^\star})=(-0.056^\circ,-0.046^\circ)$ is applied to align the projected GC with the observed position of Sgr~A$^\star$. The line-of-sight velocity is calculated by projecting the gas velocity onto the observer--cell direction, followed by an approximate LSR correction using $V_{\rm LSR}=240$~km~s$^{-1}$ in the direction of Galactic rotation.
\ts{The simulated $\ell-v_{\rm LSR}$ distributions are constructed using a 2D mass-weighted histogram. Each gas cell contributes its mass to corresponding longitude and line-of-sight velocity bin, so the resulting maps show binned gas mass distributions rather than individual gas-cell positions.}

We \tsr{reconstruct the observational data cube and} construct the longitude--velocity ($\ell-v$) map \ts{from the observational data cube} by averaging the $^{12}$CO brightness temperature over $-0.1^\circ\leq b\leq0.1^\circ$, such that $L_V(v,\ell)=\langle T_{\rm CO}(v,b,\ell)\rangle_b$. To define a representative observational contour, we \ts{first} retain the region covered at $2\sigma$ \tsr{, apply a mask with threshold $\mathrm{median}+5.7\,\mathrm{std}$, and smooth the resulting map with a window of $w=8$}. \ts{Then mask is generated algorithmically from the latitude-averaged map using a threshold of $\mathrm{median}+5.7\,\mathrm{std}$, where the median and standard deviation are estimated through iterative $2\sigma$ clipping (upto five iterations). Binary opening and closing with a $3\times3$ structure are applied to remove small isolated regions and fill small gaps, respectively, after which only the largest connected component is retained.} \tsr{Contour levels spanning the 7th--96th percentile of the processed data are then used to trace the broad molecular-gas distribution.} \ts{To construct the contour envelope, the lower and upper velocity boundaries at each longitude are determined from the 7th and 96th percentiles of the detected velocities, respectively, considering only longitude bins with at least three detected velocity pixels. The envelopes are interpolated across empty longitude bins and smoothed independently using a 1D uniform (boxcar) filter with a window of eight longitude pixels.}

The resulting contour is used as an observational reference rather than as a direct measure of molecular-gas emissivity. The synthetic $\ell-v$ diagrams represent projected gas distributions and do not include molecular excitation or radiative-transfer modelling. We then use the observational map primarily to compare the large-scale longitude and velocity extent, asymmetry, and overall position--velocity morphology of the simulated CMZ with the observed molecular-gas distribution. The same observational contour is overlaid on the synthetic $\ell-v$ maps presented in Section~\ref{sec:results} to facilitate a direct visual comparison.

\begin{figure}[ht!]
    \centering
    \includegraphics[width=1.0\linewidth]{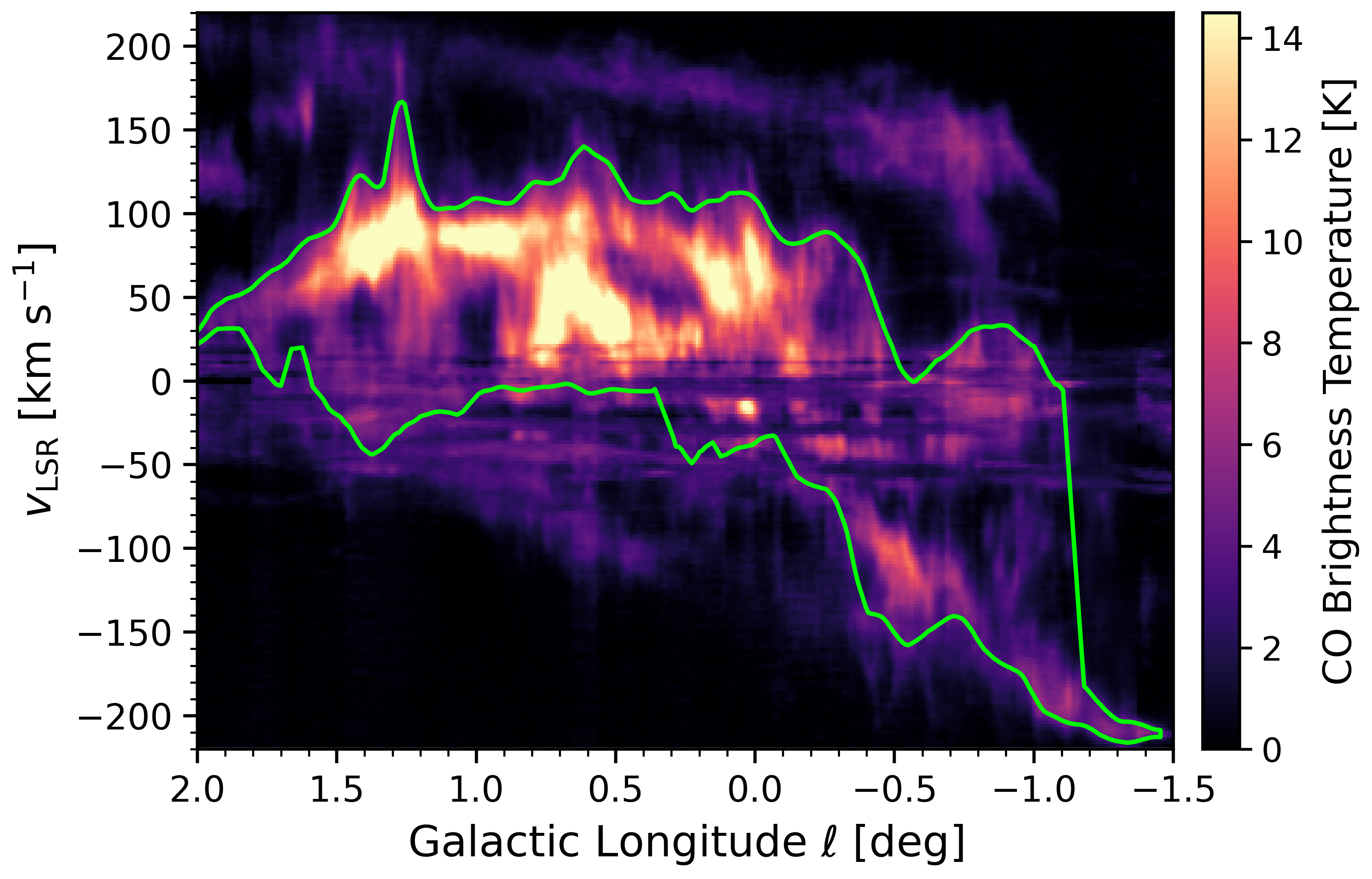}
    \caption{Longitude--velocity diagram constructed from the $^{12}$CO data obtained with the Nobeyama 45-m telescope, averaged over $-0.1^\circ\leq b\leq0.1^\circ$. The green contour traces the broad observed molecular-gas distribution using the $2\sigma$ data-coverage selection, a mask threshold of $\mathrm{median}+5.7\,\mathrm{std}$, \tsr{smoothing with a window of $w=8$, and contour levels spanning the 7th--96th percentiles of the processed data} \ts{lower and upper velocity envelopes defined by 7th and 96th percentiles of the detected velocities, and 1D boxcar smoothing with a window of $w=8$ longitude pixels}. The contour is used as an observational reference and is overlaid on the synthetic $\ell-v$ diagrams in Section~\ref{sec:results}; it is not intended to represent a radiative-transfer model of the molecular emission.}
    \label{fig:nobeyama_lv}
\end{figure}

\subsection{Simulation sequence and diagnostics}
\label{subsec:run_sequence}

The simulations are performed in successive stages, following the sequence
Initial IC $\rightarrow$ Relaxation $\rightarrow$ Cooling $\rightarrow$ AGN feedback.
The relaxed snapshot is used as the starting point for the subsequent cooling evolution, and the resulting pre-feedback configuration provides the common initial condition for the feedback calculations and the no-feedback control. The numerical setup, gravitational potential, resolution, softening lengths, and hydrodynamical parameters are kept the same between corresponding feedback and control calculations; the principal difference between the two branches is the activation of the Sgr~A$^\star$ feedback module.

All diagnostics are mass weighted and are calculated relative to the position of Sgr~A$^\star$. For each snapshot, the characteristic ring size is measured from the mass-weighted mean cylindrical radius of gas satisfying $50\leq R/{\rm pc}\leq200$. The radial width is characterized by the corresponding mass-weighted radial dispersion, while the vertical thickness is quantified using the mass-weighted 68th percentile of the absolute vertical distance, $z_{68}={\rm percentile}_{68}(|z_i|)$, for the same radial selection.

To characterize the three-dimensional orientation and shape of the CMZ, we first compute the mass-weighted centroid, $\bar{x}=\sum_i m_ix_i/\sum_i m_i$, with analogous definitions for $\bar{y}$ and $\bar{z}$, and use centered coordinates $x_i'=x_i-\bar{x}$, $y_i'=y_i-\bar{y}$, and $z_i'=z_i-\bar{z}$. 

For a selected gas component, the three-dimensional mass-weighted second-moment tensor about Sgr~A$^\star$ is
$M_{jk}=(1/M)\sum_i m_i x_{i,j}x_{i,k}$, where $M=\sum_i m_i$ and $j,k\in\{x,y,z\}$. We order its eigenvalues as $\lambda_1\leq\lambda_2\leq\lambda_3$. The eigenvector associated with $\lambda_1$ defines the normal to the best-fitting gas plane, while the eigenvectors associated with $\lambda_2$ and $\lambda_3$ define the principal directions within that plane. The corresponding in-plane axis ratio is $b/a=\sqrt{\lambda_2/\lambda_3}$ and the second-moment eccentricity is $e=\sqrt{1-\lambda_2/\lambda_3}$. We apply the eccentricity measurement to the ring-selected gas satisfying $|R-R_{\rm ring}|<1.5\sigma_R$, with $R_{\rm ring}$ and $\sigma_R$ measured for each snapshot. This quantity is a second-moment measure of the selected mass rather than the eccentricity of an exact fitted ellipse; it does not separately capture lopsidedness, and spiral structure can increase its value. Because the plane is fitted to the selected gas, the measure remains applicable to tilted or mildly warped configurations. \ts{Eccentricity measured from individual snapshots characterises the instantaneous gas distribution, while the same obtained from a time-averaged moment tensor describes the combined spatial distribution over the selected interval. These values can differ when the in-plane orientation of the gas distribution changes with time.}

The inclination of the gas relative to the Galactic plane is measured as $\theta_{\rm tilt}=\cos^{-1}(|\hat{\boldsymbol n}\cdot\hat{\boldsymbol z}|)$, where $\hat{\boldsymbol n}$ is the normal to the best-fitting gas plane and $\hat{\boldsymbol z}$ is the Galactic-plane normal. We evaluate this quantity for three selections: all gas within $R<250$~pc, the densest 10\% of that gas, and the ring-selected component.

For the synthetic observer-frame projections, the observer is placed at a Galactocentric distance of $R_\odot=8.2$~kpc in the simulation midplane. The simulation $x$--$y$ plane is identified with the Galactic plane, with the $z$-axis perpendicular to it. Gas rotates counter-clockwise when viewed from $+z$, and longitude increases toward $+x$. A small angular offset, $(\ell_{\rm SgrA^\star},b_{\rm SgrA^\star})=(-0.056^\circ,-0.046^\circ)$, is applied to align the projected GC with the observed position of Sgr~A$^\star$ \citep{yusef1999position}. The line-of-sight velocity is obtained by projecting the gas velocity onto the observer--cell direction and applying the approximate LSR correction, $v_{\rm LSR}=\boldsymbol v\cdot\hat{\boldsymbol n}-240\,{\rm km\,s^{-1}}\hat n_x$.

The longitudinal asymmetry is quantified within $|\ell|<2^\circ$ as $A_\ell=M(\ell>0)/M(\ell<0)$, with the corresponding positive-longitude mass fraction $f_+=A_\ell/(1+A_\ell)$. \ts{This diagnostic provides a useful comparison with the observed longitudinal asymmetry, although the comparison is not strictly one-to-one because our measurement is based on simulated gas mass rather than molecular-line emission.} The synthetic $\ell$--$v$ maps contain all gas and are mass weighted, without imposing a latitude cut. The characteristic ring thickness of $z_{68}\simeq5$--10~pc corresponds to $|b|\lesssim0.07^\circ$, so the $|b|\leq0.1^\circ$ latitude range used for the observational $^{12}$CO map has only a small effect on the dense ring component. The synthetic $\ell$--$v$ distributions therefore represent projected gas mass rather than molecular-line emissivity and are used primarily to compare the large-scale longitude and velocity extent, asymmetry, and position--velocity morphology. The detailed projection and comparison with the reprocessed $^{12}$CO data are described in Section~\ref{subsec:nobeyama12co}.

Finally, we track the Jeans resolution throughout the simulations. For each Voronoi cell, the characteristic cell radius is $r_{\rm cell}=(3V_{\rm cell}/4\pi)^{1/3}$, where $V_{\rm cell}$ is the cell volume. The local Jeans length is calculated from the instantaneous gas density and specific internal energy, and the Jeans-resolution parameter is defined as $N_J=\lambda_J/r_{\rm cell}$. We adopt $N_J\geq4$ as the resolution criterion and use this quantity to follow the numerical resolution through the relaxation, cooling, and AGN-feedback phases.


\section{Results}
\label{sec:results}

\subsection{Pre-feedback Evolution}
\label{subsec:results_evolution}

\begin{figure*}
\centering
\includegraphics[width=\linewidth]{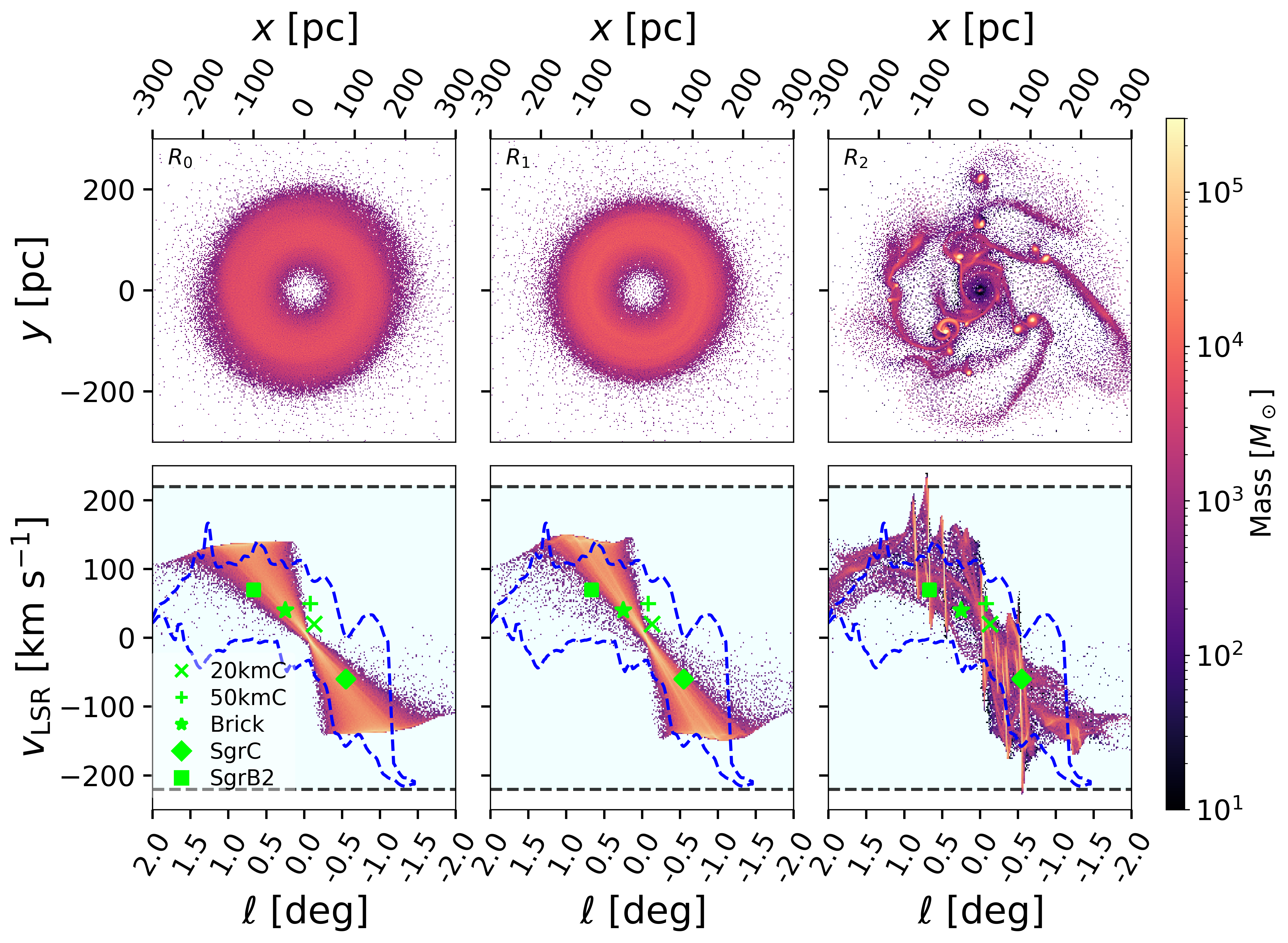}
\caption{
Evolution of the pre-feedback CMZ configuration. Top panels: face-on gas \tsr{surface density} \ts{mass distribution} for (a) relaxed configuration after $\sim10$~Myr of evolution in the fixed external potential, (b) a representative state from the subsequent self-gravity-only evolution, and (c) cooling-enabled pre-feedback state used to initialize the AGN calculations. Bottom panels: corresponding synthetic longitude--line-of-sight velocity ($\ell$--$v_{\rm LSR}$) distributions, with observational $^{12}$CO emission contour overlaid in blue dashed curve for comparison. \ts{The face-on maps follows the gas mass summed within each \(2\times2\) pc spatial pixel, rather showing a surface-density projection. The colour scale therefore represents mass per pixel in \(M_\odot\).} Cooling concentrates the gas toward the midplane and produces moderate non-axisymmetry, while the self-gravity-only configuration remains close to axisymmetric. \ts{The observational $^{12}$CO contour is overlaid in blue dashed curve to show large-scale position--velocity structure. The green markers indicate the locations of the 20~km~s$^{-1}$ cloud, 50~km~s$^{-1}$ cloud, the Brick, Sgr~C, and Sgr~B2. The labels \(R_0\), \(R_1\), and \(R_2\) identify the corresponding simulation stages summarised in Table~\ref{tab:simulation_summary}.}
}

\label{fig:cmz_control_faceon}
\end{figure*}

The pre-feedback evolution produces a progressively more concentrated and moderately non-axisymmetric CMZ ring (Figure~\ref{fig:cmz_control_faceon}). After the initial relaxation, the ring settles to a low eccentricity of $e\simeq0.18$ ($R_0$ run) with a stable radial extent and no persistent large-scale clumping or strong radial redistribution. Extending this evolution to $\sim100$~Myr does not noticeably change the characteristic radius, eccentricity, radial extent, or overall surface-density distribution. The self-gravity-only state ($R_1$) remains nearly axisymmetric, with $e\simeq0.12$, showing that gas self-gravity does not by itself generate a strongly eccentric ring.

With cooling enabled in $R_2$, the gas becomes more concentrated toward the midplane and forms a thinner, higher-surface-density ring. The surface-density peak lies at $R\simeq80$--$100$~pc, while the characteristic mass-weighted radius is $115$--$120$~pc. By $t=21.52$~Myr, the ring has developed a clear central cavity and moderate non-axisymmetry, reaching $e\sim0.3$. At late times, the cooling-enabled run begins to develop unresolved fragmentation in the absence of the Jeans-stability floor. The $t=21.52$~Myr state provides the common evolved pre-feedback configuration for subsequent feedback calculations.

\subsection{Response to AGN feedback: morphology, eccentricity, and $\ell$--$v$ structure}
\label{subsec:results_morphology}

\begin{figure*}
\centering
\includegraphics[width=\linewidth]
{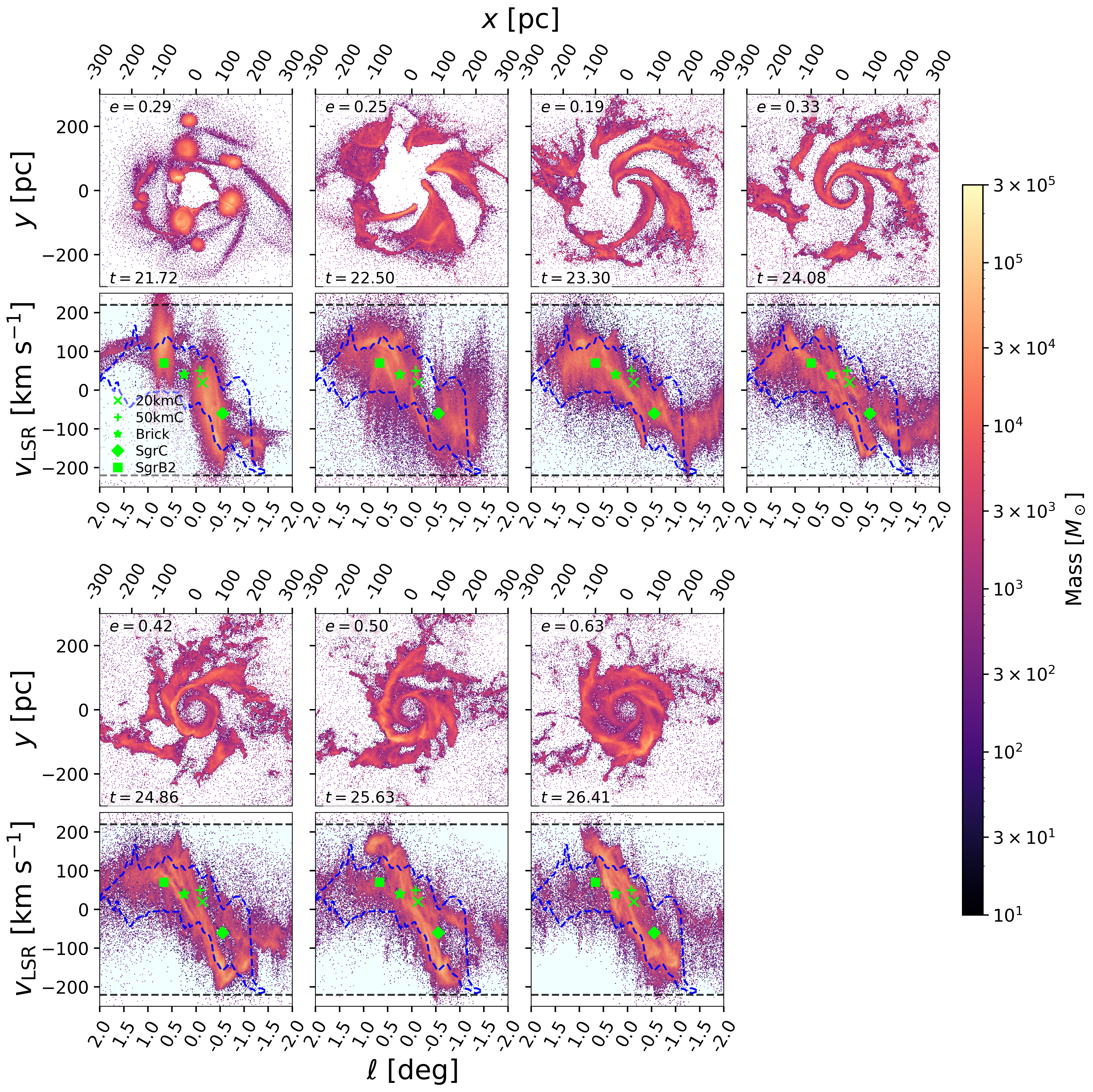}
\caption{
Evolution of the face-on gas \tsr{surface density} \ts{mass distribution} (top row) and synthetic $\ell$--$v_{\rm LSR}$ distribution (bottom row) for the fiducial $nP6$ AGN feedback model, with $\lambda_{\rm Edd}=0.3$, $\epsilon_{\rm f}=0.3$, a feedback episode duration of $1$~Myr, and radiative cooling enabled.
The seven columns show successive snapshots from $t=21.72$ to $26.41$~Myr. The eccentricity measured from the three-dimensional mass-weighted second-moment tensor is indicated in each face-on panel. Following the onset of feedback, the initially compact ring develops increasingly elongated, asymmetric, and spiral-like structure, with the eccentricity reaching $e=0.63$ in the final snapshot. \ts{Similar as before, the colour scale here and in all figures represent gas mass in \(M_\odot\) per pixel.} The observational $^{12}$CO contour is overlaid in blue dashed curve to indicate the large-scale position--velocity structure, \tsr{and} \ts{while} the \ts{green} \tsr{cyan} markers indicate the locations of the 20~km~s$^{-1}$ cloud, 50~km~s$^{-1}$ cloud, \tsr{and} the Brick\ts{, Sgr~C and Sgr~B2}.
}
\label{fig:faceon_lv_np6}
\end{figure*}

We next examine how the pre-feedback CMZ responds to the fiducial Sgr~A$^\star$ outburst. The fiducial $nP6$ model has $\lambda_{\rm Edd}=\epsilon_{\rm f}=0.3$, a feedback duration of $1$~Myr, and radiative cooling enabled. Its face-on gas distribution and corresponding synthetic $\ell$--$v_{\rm LSR}$ maps are shown in Figure~\ref{fig:faceon_lv_np6}. The initially compact ring develops increasingly elongated and asymmetric structure following the outburst, with spiral-like features and gas redistributed over a broader radial range. The ring remains identifiable throughout the evolution, but its morphology becomes progressively more eccentric at later times.

The eccentricity initially decreases from $e=0.29$ at $t=21.72$~Myr to $e=0.25$ and $0.19$ at $22.50$ and $23.30$~Myr, respectively, before increasing to $e=0.33$, $0.42$, $0.50$, and $0.63$ at $24.08$, $24.86$, $25.63$, and $26.41$~Myr. It reaches a maximum of $e\simeq0.65$ at $t\simeq26.6$~Myr and then remains at $e\simeq0.58$--$0.63$ until $\sim29$~Myr. Thus, the eccentric response develops progressively after the outburst rather than appearing immediately when the energy injection begins.

The corresponding no-feedback evolution reaches a transient eccentricity of $e\simeq0.4$ before declining to $e\simeq0.2$--0.3, whereas the fiducial outburst strengthens the eccentricity of the ring and sustains it by maintaining $e\simeq0.58$--$0.63$ for several Myr.

The delayed growth also shows that the morphological response is not set by the duration of the energy injection alone. The feedback ends at $t=22.50$~Myr, whereas the eccentricity continues to grow for several Myr and reaches its maximum about $4$~Myr later. This response time is comparable to the orbital timescale at the CMZ radius. The growing distortion is predominantly elliptical rather than lopsided. The $m=2$ Fourier amplitude of the ring mass about Sgr~A$^\star$ increases from $0.05$ at $25$~Myr to $0.24$ at $26.8$~Myr, consistent with the measured axis ratio of the late-time ring, while the $m=1$ amplitude decreases from $0.30$ at $23.5$~Myr to $0.06$ at $28.5$~Myr. Measuring the second moments about the ring centroid rather than Sgr~A$^\star$ gives $e=0.60$--$0.62$ between $26.4$ and $28$~Myr, indicating that the late eccentric ring remains centered on the black hole.

The radial response of the ring provides a complementary view of this evolution. In $nP6$, the mass-weighted ring radius \ts{within $50\leq R/{\rm pc}\leq200$} increases from about $116$~pc to $147$~pc at $t\simeq23.5$~Myr, contracts to $113$~pc near $25.5$~Myr, and then reaches a second\ts{, weaker} maximum of $127$~pc at $\simeq27.1$~Myr (Figure~\ref{fig:cmz_diagnostics}). The successive maxima are separated by $\simeq3.6$~Myr. For the approximately flat rotation curve adopted here, $\kappa=\sqrt{2}\,\Omega$ gives an epicyclic period of $3.7$--$4.0$~Myr at $R=120$--$130$~pc for $v_{\rm circ}=140$~km~s$^{-1}$, close to the measured radial oscillation period. \tsr{We do not fit the oscillation or assign a unique fraction of the eccentricity to this radial response, but the agreement in timescales supports an interpretation in terms of an epicyclic response to the radial impulse from the outburst.} \ts{However, the radial excursion ($\sim15$--$30$~pc) remains smaller than or comparable to the intrinsic radial dispersion $\sigma_R$ of the ring and is damped after the first rebound. Rather than representing a pure linear epicyclic mode at a single radius, this variation reflects the coupled hydrodynamical response of a radially broad, self-gravitating ring to the outward-propagating feedback shock and pressure wave, subsequent radiative cooling, non-axisymmetric spiral/eccentric redistribution, and gas exchange across the fixed $50$--$200$~pc measurement annulus.}

The corresponding synthetic $\ell$--$v_{\rm LSR}$ distribution broadens after the outburst and develops additional curved and asymmetric structures, with gas extending over a wider range of line-of-sight velocity. The fiducial model retains the inclined ridge and the overall extent of the observed CMZ position--velocity structure, while the additional structures produced after the outburst broaden the distribution in both longitude and velocity. The synthetic maps trace projected gas mass rather than molecular-line emission, and are therefore used here to assess the large-scale position--velocity structure.

We quantify the simulated $\ell$--$v_{\rm LSR}$ structure over $|\ell|<2^\circ$ and $|v_{\rm LSR}|<250$~km~s$^{-1}$ using 22 snapshots between 25.0 and 29.2~Myr and 24 observer azimuths \ts{uniformly spaced over $0^\circ$--$345^\circ$ in $15^\circ$ increments}. In $nP6$, 69\% of the simulated mass lies inside the observed envelope and 77\% of its area is populated, while the corresponding control values are 71\% and 73\%. The cloud-percentile distributions likewise overlap (Table~\ref{tab:lv_metrics}). The differences between the two runs are modest. Both runs reproduce the broad inclined ridge and its $\sim\pm1.5^\circ$ longitude and $\sim\pm150$~km~s$^{-1}$ velocity extent. The additional curved and asymmetric structures in the feedback run suggest that the outburst can modify the projected gas distribution.

\begin{table}[htpb]
\scriptsize
\setlength{\tabcolsep}{3pt}
\centering
\caption{$\ell$--$v$ comparison with the $^{12}$CO envelope, as median and 16th--84th percentile range over 22 snapshots (25.0--29.2~Myr) and 24 observer azimuths \ts{, $0^\circ$--$345^\circ$ in $15^\circ$ uniform increments}. $f_{\rm in}$ is the share of simulated mass inside the envelope, $C$ the share of the envelope area holding $\ge100\,M_\odot$ per pixel, and the last three columns are mass percentiles of the pixel boxes around the 20 and 50~km\,s$^{-1}$ clouds and the Brick.}
\label{tab:lv_metrics}
\begin{tabular}{|l|c|c|c|c|c|}
\hline
Run & $f_{\rm in}$ (\%) & $C$ (\%) & 20\,km\,s$^{-1}$ & 50\,km\,s$^{-1}$ & Brick \\
\hline
$nP6$ & 69 (62--73) & 77 (72--82) & 77 (62--89) & 61 (42--79) & 84 (71--94) \\
Control & 71 (68--73) & 73 (62--85) & 63 (48--77) & 46 (34--59) & 83 (74--91) \\
\hline
\end{tabular}
\end{table}

\subsection{Radial, vertical, and longitudinal structure}
\label{subsec:results_geometry}

\begin{figure*}
\centering
\includegraphics[width=\linewidth]
{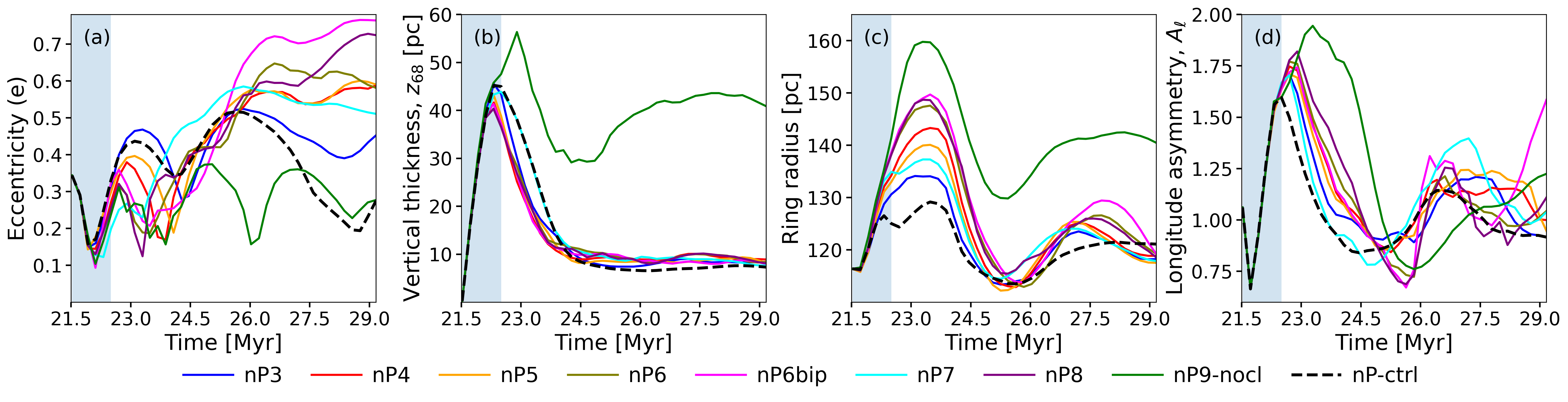}
\caption{
Time evolution of the main morphological diagnostics for the AGN feedback simulations and the no-feedback control. (a) Eccentricity $e$ of the CMZ ring, (b) characteristic vertical thickness $z_{68}$, (c) characteristic ring radius, and (d) longitude mass-asymmetry ratio $A_{\ell}$. The quantities are shown for the $nP3$--$nP8$ feedback models, $nP9_{\rm nocl}$ model, the bipolar $nP6_{\rm bip}$ calculation, and the $nP_{\rm ctrl}$. Here, $z_{68}$ is defined as the 68th percentile of $|z|$ for the selected gas distribution, while $A_{\ell}$ is calculated from the gas mass at positive and negative Galactic longitude within $|\ell|<2^\circ$. The shaded regions indicate the feedback episode intervals for the corresponding feedback models. The $nP9_{\rm nocl}$ run isolates the effect of removing radiative cooling, while $nP_{\rm ctrl}$ provides a reference for the evolution in the absence of AGN feedback. The bipolar $nP6_{\rm bip}$ calculation tests the sensitivity of the morphological response to the angular distribution of the injected feedback.
}
\label{fig:cmz_diagnostics}
\end{figure*}

Figure~\ref{fig:cmz_diagnostics} follows the ring radius, thickness and asymmetry \ts{over time}. The mass-weighted radius starts at 116~pc. In the runs with cooling it expands to a peak of 134--150~pc and contracts again, in the oscillation described above; in $nP9_{\rm nocl}$ the peak is 160~pc. The height $z_{68}$ rises to 40--46~pc while the feedback is on (56~pc in $nP9_{\rm nocl}$) and falls back to 8--10~pc within about 2.5~Myr in the runs with cooling, so the thickening is temporary. In $nP9_{\rm nocl}$ it stays near 40~pc. Thus, for the short-duration cooling-enabled models, the feedback-driven radial expansion and vertical thickening are followed by re-contraction and re-flattening rather than permanent disruption of the ring.

\begin{figure}
\centering
\includegraphics[width=\linewidth]{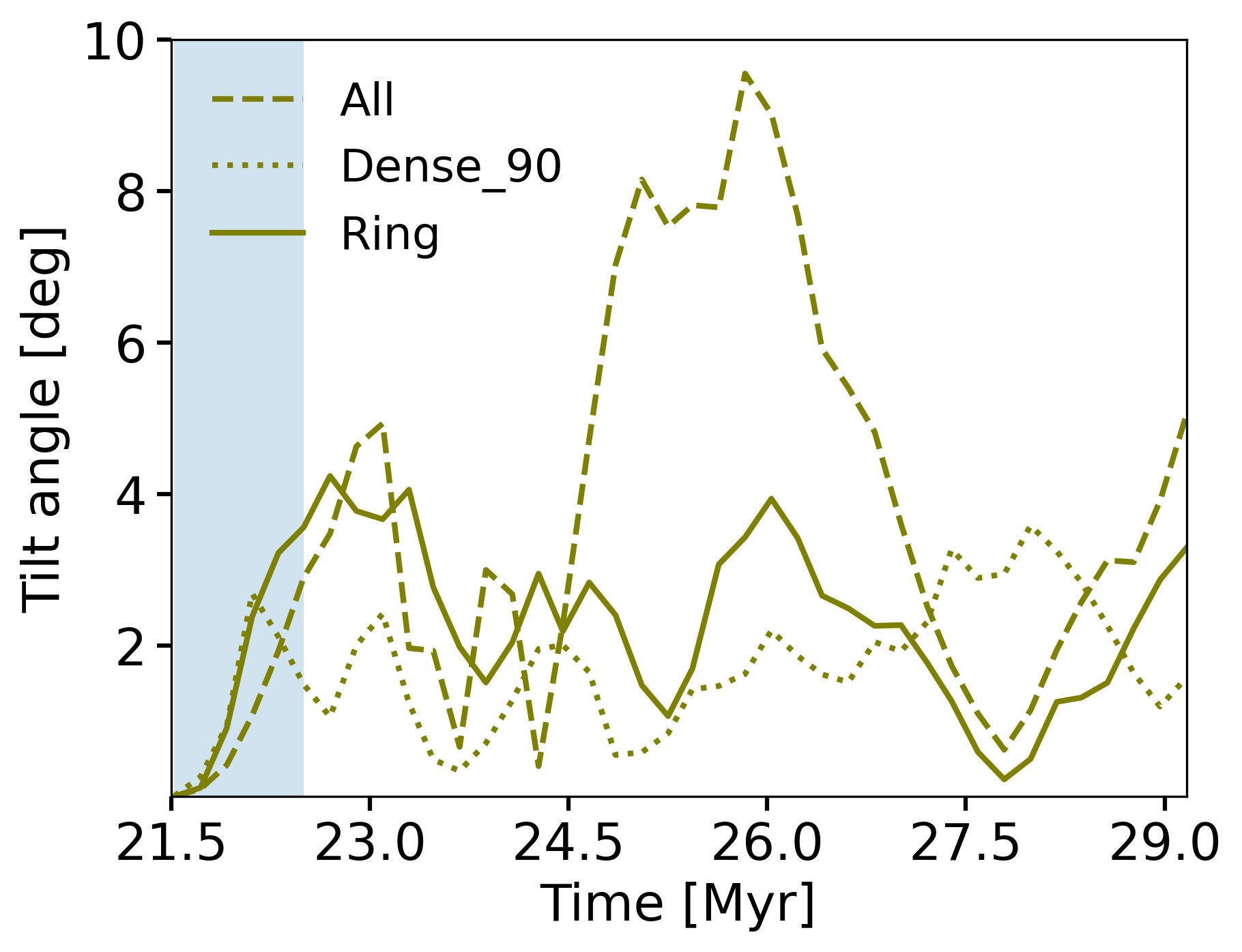}
\caption{Inclination of the gas relative to the Galactic plane in $nP6$ for all gas within 250~pc (\texttt{All}), the densest 10\% of that gas (\texttt{Dense$\_$90}) and the ring gas (\texttt{Ring}). The shaded band is the feedback episode.}
\label{fig:cmz_tilt_nP6}
\end{figure}

Figure~\ref{fig:cmz_tilt_nP6} shows the tilt in the fiducial run. The dense gas and the ring stay within a few degrees of the Galactic plane, and the ring tilt peaks at about $4^\circ$. The tilt of all gas within 250~pc reaches $\sim9.6^\circ$, driven by diffuse gas outside the ring. This is consistent with the expected $2^\circ$--$4^\circ$ inclination of the CMZ inferred by \citet{tress2020} and references therein, with the dense ring in our simulation reaching a comparable tilt.

The mass \ts{asymmetry} ratio $A_\ell$ peaks at 1.7--1.9 at 22.7--23.0~Myr, near the end of the injection, in all runs with cooling, and falls to 0.7--0.8 by 25.5~Myr (Figure~\ref{fig:cmz_diagnostics}d). Afterwards it oscillates between 0.9 and 1.3. These numbers belong to our standard observer direction, and the ratio depends on that direction. For $nP6$ at 22.9~Myr, near the peak, $A_\ell$ is 1.65 and 1.67 at azimuths of $0^\circ$ and $30^\circ$, stays above unity from $330^\circ$ to $90^\circ$ (1.06--1.67), and falls to 0.53 at $180^\circ$; it exceeds unity for 5 of the 12 directions we sampled. The size of the imbalance, a factor of 1.7--1.9 towards one side, is therefore similar wherever one side dominates, but which side it is depends on where the observer stands, and the model does not single out positive longitude. The observed dense CMZ has 70--75\% of its mass at positive longitude, i.e.\ $A_\ell=2.3$--3.0 \citep{sormani2018,Battersby2025}, which is more than the largest imbalance we find ($f_+=0.65$). The simulated imbalance is also short-lived, unlike the eccentricity. \tsr{Since we use total gas mass and not molecular emission, the comparison is only qualitative.} \ts{Although our simulations do not distinguish between molecular and diffuse gas, the total gas mass provides an upper bound on the molecular gas mass, and the bulk of the dense molecular component is expected to contribute to the simulated gas distribution. The simulated longitudinal asymmetry therefore provides a useful comparison with the observed molecular-gas asymmetry, although the two need not agree exactly because of the contribution of diffuse gas.}

\subsection{Dependence on feedback strength, duration, cooling, and geometry}
\label{subsec:results_parameter}

As seen in Table~\ref{tab:agn_runs_summary}, the response to increasing the nominal injected energy is not proportional over the range explored. From $nP3$ ($2.6\times10^{56}$~erg) to $nP6$ ($1.6\times10^{57}$~erg), a factor of six, $e$ at 26.4~Myr goes from 0.51 to 0.63, and at 29~Myr from 0.45 to 0.58, where it stays: $nP4$, $nP5$ and $nP6$ all end at 0.58--0.59 although their energies differ by a factor of three. The values of $e$ in individual runs also swing by up to $\sim0.1$ over a few Myr (Figure~\ref{fig:cmz_diagnostics}a), so differences of 0.03--0.06 between models at one time mean little. Over the range explored here, increasing the nominal injected energy therefore does not produce a proportional increase in the late-time eccentricity.

The duration has a clearer effect. At fixed $\lambda_{\rm Edd}=\epsilon_{\rm f}=0.3$, the eccentricity at 29~Myr rises from 0.51 for 0.5~Myr ($nP7$) to 0.58 for 1~Myr and 0.72 for 2~Myr ($nP8$). The peak radius follows the same order (137, 147 and 148~pc), and $nP8$ has the most extended and irregular gas distribution. Thus, over the durations explored here, the duration of the forcing has a clearer effect on the final state than increasing its strength.

\begin{figure*}
\centering
\includegraphics[width=\linewidth]
{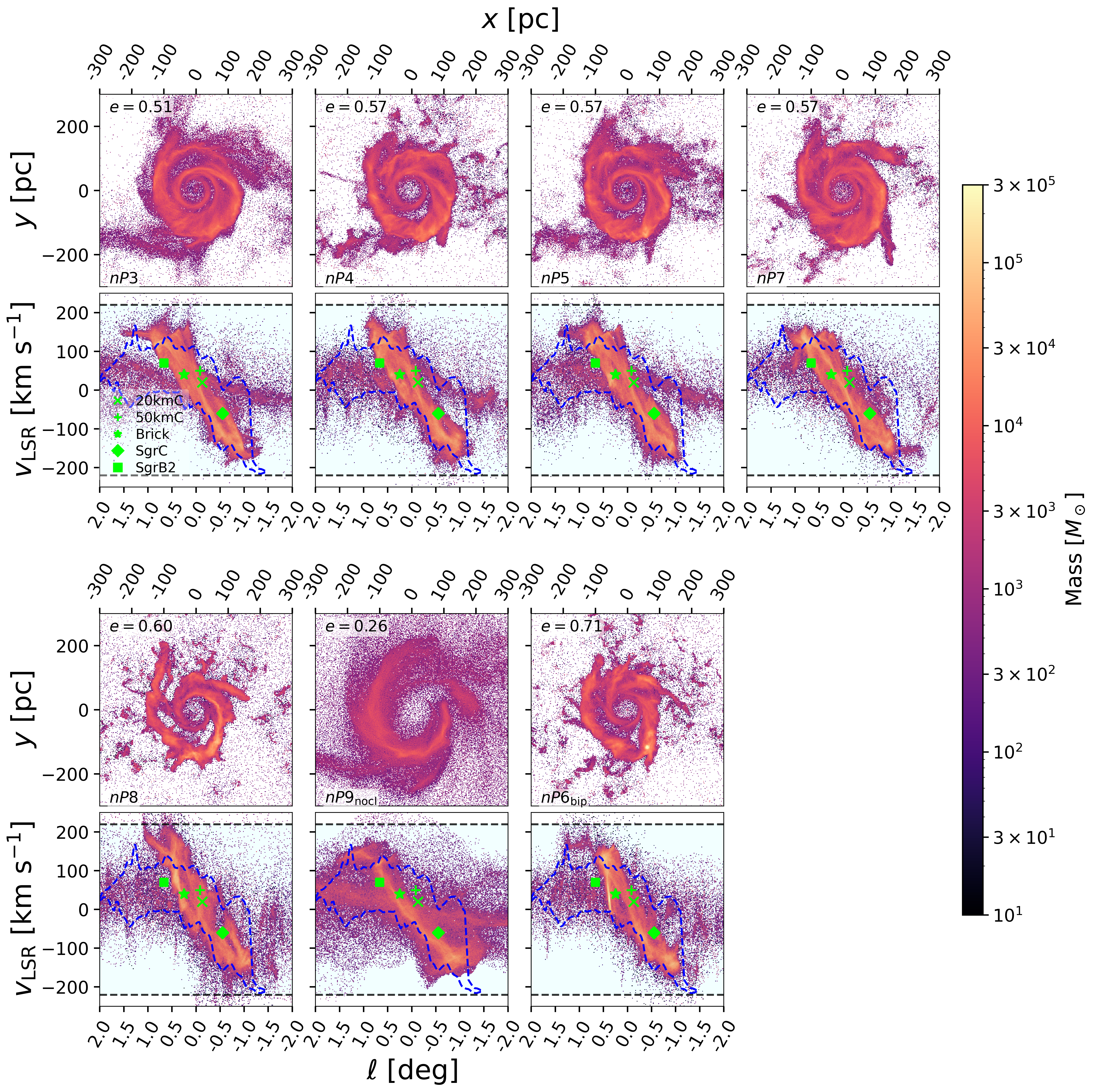}
\caption{
Final-state comparison of the face-on gas \tsr{surface density} \ts{mass distribution} (top row) and synthetic $\ell$--$v_{\rm LSR}$ distribution (bottom row) for the AGN feedback models. From left to right, the panels show $nP3$, $nP4$, $nP5$, $nP7$, $nP8$, $nP9_{\rm nocl}$, and the bipolar version of $nP6$ ($nP6_{\rm bip}$). \ts{The model identifier is indicated in the lower-left corner of each face-on panel.} The fiducial $nP6$ model is not included here because its full temporal evolution is shown in Figure~\ref{fig:faceon_lv_np6}. All panels correspond to comparison snapshots at $t\simeq26.4$~Myr. The corresponding eccentricities are indicated in the face-on panels. The models differ in Eddington ratio, feedback coupling efficiency, feedback episode duration, cooling, and feedback geometry as summarized in Table~\ref{tab:agn_runs_summary}. The blue dashed curves in the $\ell$--$v_{\rm LSR}$ panels show the observational $^{12}$CO contours, while the \tsr{cyan} \ts{green} markers indicate the same molecular-cloud reference positions used in Figure~\ref{fig:faceon_lv_np6}.
}
\label{fig:faceon_lv_all}
\end{figure*}

Without cooling ($nP9_{\rm nocl}$, same feedback as $nP8$) the gas stays diffuse and thick, with $e\simeq0.26$--0.28 and the largest radial excursion (160~pc). Cooling acts in the dense gas of the CMZ, so $nP9_{\rm nocl}$ is a limiting case for the thermodynamics and not a model of the CMZ. The bipolar model $nP6_{\rm bip}$ reaches $e=0.71$ at 26.4~Myr and 0.78 at 29~Myr, so the shape of the ring also depends on how the energy is spread in angle. It is a geometry test and not an additional principal model. \ts{The face-on gas distributions and corresponding synthetic $\ell$--$v_{\rm LSR}$ maps of these models at $t\simeq26.4$~Myr are compared in Figure~\ref{fig:faceon_lv_all}.}

Sustained forcing changes the outcome. The extreme $nP12$ model with $\lambda_{\rm Edd}=\epsilon_{\rm f}=1$ produces substantially stronger gas redistribution and disrupts the coherent ring. Similarly the 5 and 10~Myr episodes ($nP13$, $nP14$) last for about one and two orbital periods. They progressively disperse the gas, and the ring does not survive to the end of the run (Appendix~\ref{app:long_feedback}). These longer and stronger episodes therefore probe a different regime from the principal 0.5--2~Myr feedback suite and are used as extreme sensitivity tests rather than as representative models.

\subsection{Numerical and model robustness}
\label{subsec:robustness}

We test the sensitivity of the principal response to the gravitational softening, the adopted external potential, and the Jeans-resolution treatment. These tests do not change the qualitative conclusion that a short feedback episode can produce a strongly eccentric ring, although the timing and late-time amplitude of the response depend on the numerical and potential choices.

Lowering the softening from $2$~pc to $1$~pc ($nP10$) and $0.5$~pc ($nP11$) gives peak eccentricities of $e=0.65$ and $0.74$, respectively, compared with $e=0.65$ for $nP6$. The peaks occur earlier at smaller softenings, while the $0.5$~pc run develops strong small-scale structure and approaches the numerical resolution limit. The principal conclusion is therefore robust in peak amplitude, although the persistence of the high-eccentricity state is resolution dependent. We retain $2$~pc for the main calculations. Detailed softening tests are presented in Appendix~\ref{app:softening_tests}.

We also vary the external potential by reducing the black-hole softening from 10 to 5~pc, decreasing the bar strength from $\epsilon_{\rm bar}=0.15$ to 0.1, and changing the bar scale length from 150 to 120 and 200~pc. 
All of them show the same behavior as $nP6$: a radial swing between $\sim113$ and $\sim150$~pc, a thickening to $\sim40$~pc that relaxes within 2.5~Myr, an $A_\ell$ peak of 1.7--1.8 and a peak eccentricity of 0.59--0.67. The eccentricity at 29~Myr varies more, from 0.41 to 0.59. Thus, the existence of the eccentric response is not tied to one particular choice of black-hole softening or bar parameters, although the detailed late-time amplitude remains model dependent.

\begin{figure}
\includegraphics[width=\linewidth]{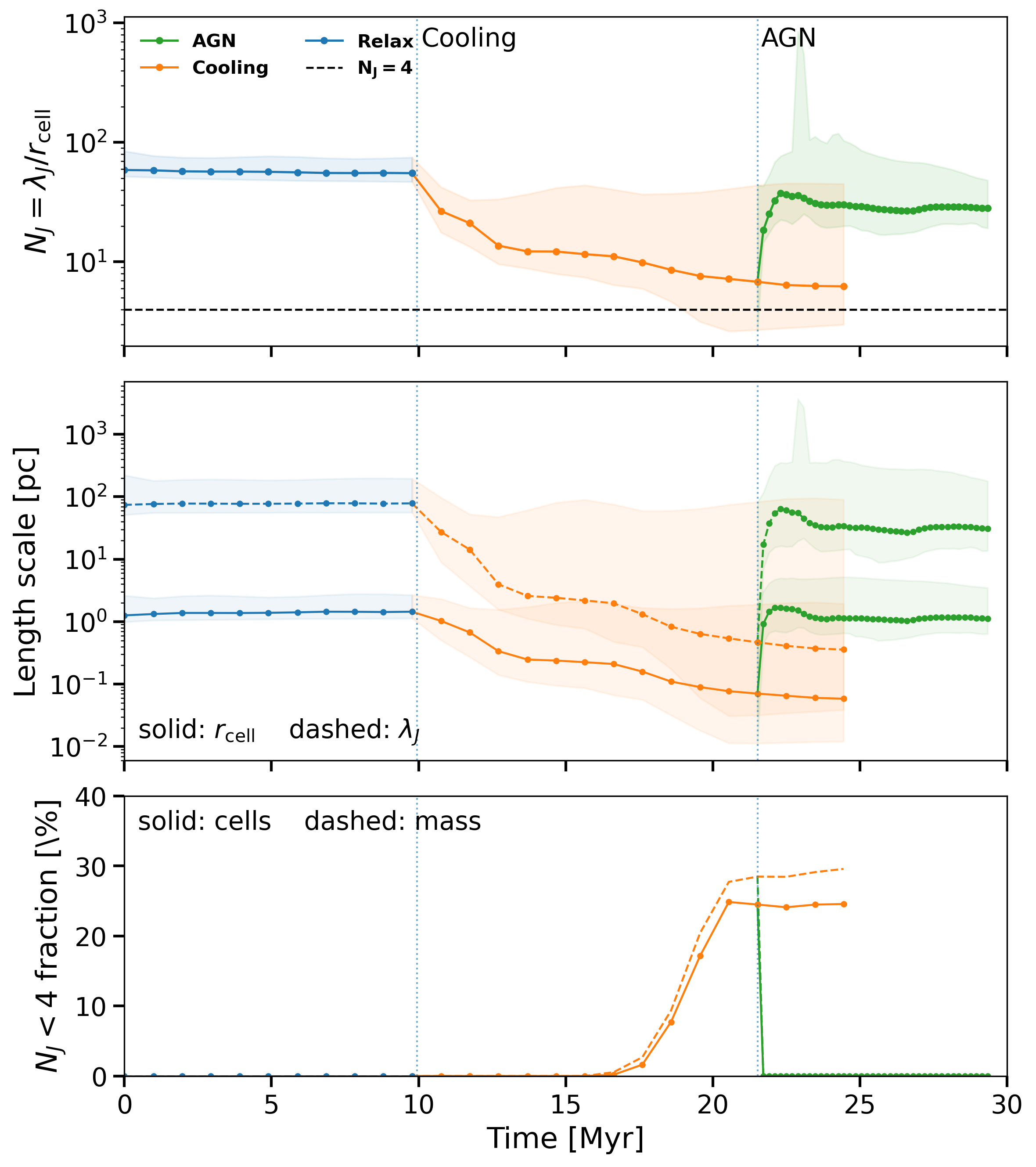}
\caption{Evolution of the Jeans resolution of the gas during the relaxation \ts{(blue)}, cooling/self-gravitating \ts{(orange)}, and \ts{fiducial} AGN-feedback \ts{(green)} phases. The top panel shows the median Jeans resolution, $N_J=\lambda_J/r_{\rm cell}$, with the shaded regions indicating the 10th--90th percentile range of the cell population. The dashed horizontal \ts{black} line marks the adopted resolution criterion, $N_J=4$. The middle panel shows the corresponding Jeans length, $\lambda_J$ \ts{(dashed lines)}, and volume-equivalent Voronoi-cell radius, $r_{\rm cell}=(3V_{\rm cell}/4\pi)^{1/3}$ \ts{(solid lines)}, with their 10th--90th percentile ranges. The bottom panel shows the fractions of gas cells \ts{(solid lines)} and gas mass \ts{(dashed lines)} with $N_J<4$. The vertical dotted lines mark the transition from the relaxation to the cooling/self-gravitating sequence at $t\simeq10$~Myr and the initialization of the AGN-feedback branch at $t=21.52$~Myr. The AGN branch is initialized from the cooling state at $t=21.52$~Myr, after which the median Jeans resolution increases and the fraction of unresolved cells and gas mass drops to zero.}
\label{fig:jeans_resolution}
\end{figure}

The Jeans resolution is most restrictive during the cooling phase before the feedback (Figure~\ref{fig:jeans_resolution}). The median $N_J$ falls from 27 at 10.8~Myr to 6.2 at 24.4~Myr, and 25\% of the cells (30\% of the mass) have $N_J<4$ at late times. At $t=21.52$~Myr the median is 6.8. The feedback runs and the control both start with the Jeans floor on. The median $N_J$ then rises to 18 in the first output and to 30--40 later, and no cell falls below 4. The unresolved fragmentation before 21.5~Myr is therefore part of the initial state of every run, and the floor treats it in the same way in the feedback runs and in the control.

\section{Discussion}
\label{sec:discussion}

\subsection{Physical motivation and feedback regime}
\label{subsec:feedback_motivation}

The feedback prescriptions explored here are intended to represent the large-scale consequences of nuclear energy and momentum injection rather than the unresolved wind- or jet-launching physics directly. We adopt a centrally weighted injection as the fiducial geometry and a bipolar prescription as a controlled geometry test. The equal thermal--kinetic partition and the $30$~pc coupling radius are phenomenological choices that allow us to study how a compact nuclear perturbation couples to the larger CMZ rather than to model the unresolved accretion and outflow-launching region in detail.

For the fiducial $nP6$ model, the coupled luminosity is $L_{\rm feed}\simeq5.0\times10^{43}$~erg~s$^{-1}$ and the nominal injected energy over $1$~Myr is $E_{\rm feed}\simeq1.6\times10^{57}$~erg. The relaxed CMZ has a characteristic radius of $\sim120$~pc, an enclosed mass of $\simeq5.5\times10^8\,M_\odot$, and $v_{\rm circ}\simeq140$~km~s$^{-1}$. For $M_{\rm gas}=10^8\,M_\odot$, the corresponding global gravitational binding-energy scale is
$E_{\rm bind}\sim GM_{\rm gas}M(<R)/R\simeq4\times10^{55}$~erg, so the nominal feedback budget is about 40 times larger. This ratio does not imply that the CMZ becomes unbound. The energy is deposited within the central $30$~pc rather than throughout the ring, and its subsequent partition between thermal energy, kinetic motion, cooling, and orbital redistribution determines the large-scale response. 

A complementary momentum comparison gives the same distinction. The radiation-momentum scale is $L_{\rm feed}/c\simeq1.7\times10^{33}$~dyn, only about $1.6\%$ of the characteristic gravitational weight of the simulated CMZ. Moreover, the kinetic channel in our prescription is implemented as an energy-driven velocity kick, so its momentum injection is determined by the resolved gas mass and spatial weighting rather than by $L_{\rm feed}/c$. The response should therefore not be interpreted as direct radiation-pressure lifting of the entire CMZ. Instead, the feedback acts locally and launches a hydrodynamic and gravitational perturbation that is transmitted to the surrounding rotating gas.

The adopted $1$~Myr duration is likewise a controlled choice rather than a claim that Sgr~A$^\star$ has a universal $1$~Myr duty cycle. At $R\simeq120$~pc, the orbital period is $\sim5.3$~Myr, so the fiducial episode acts over only $\sim0.2$ of an orbit. This allows us to examine the response to a relatively rapid nuclear perturbation, while the $5$--$10$~Myr experiments probe a different regime in which the forcing persists for approximately one or more orbital periods. Previous models of Sgr~A$^\star$ activity have also considered $\sim1$~Myr outbursts in connection with the Fermi bubbles \citep{Zubo2012,Zubovas2015}, providing context for this choice. The purpose here, however, is to test the dynamical consequence of such an episode rather than to reconstruct the detailed activity history of Sgr~A$^\star$.

\subsection{AGN feedback as an additional driver for CMZ evolution}
\label{subsec:discussion_driver}

The main result of this work is that a short episode of Sgr~A$^\star$ activity can substantially reshape an already-established CMZ ring. The fiducial $nP6$ model develops a strongly eccentric configuration with $e\simeq0.6$, which persists for several Myr after the feedback episode has ended. The response is accompanied by coherent radial and vertical redistribution, with the ring expanding to $\sim145$--$150$ pc, thickening to $z_{68}\sim40$ pc, and subsequently re-contracting and re-flattening as the gas cools. The matched control also becomes transiently eccentric, reaches up to $e\simeq0.4$, then subsequently relaxes to lower eccentricity. The outburst substantially enhances the late-time amplitude and persistence of the non-axisymmetric response. This distinction is important when interpreting the feedback as an additional dynamical driver rather than as the sole origin of the CMZ morphology.

The simulated eccentricity is substantial, \tsr{but does not fully reproduce the most elongated observational estimates of the CMZ} \ts{though a direct comparison with observational geometry models requires caution}. The fiducial value $e\simeq0.63$ corresponds to $b/a\simeq0.78$, compared with $e\simeq0.8$ ($b/a\simeq0.6$) for the Molinari et al.~\citep{molinari2011} \ts{closed elliptical} ring. \ts{Subsequent studies have shown that a single closed ellipse does not capture the full kinematic and three-dimensional structure of the CMZ. This motivates open-stream orbital models along $x_2$-like orbits \citep{kruijssen2015dynamical,Henshaw2016} as well as updated inclined 3D elliptical-ring and stream geometries derived from recent 3D-CMZ analyses \citep{walker20253d,lipman20263d}.} These quantities are not directly identical, since \tsr{the observed estimate describes a projected geometric structure whereas} our diagnostic is a 3D mass-weighted second moment \ts{rather than a parametric fit to projected molecular-line emission and our simulations do not include a live rotating bar that sustains $x_2$ stream kinematics}. \tsr{The comparison therefore indicates that the feedback-driven response reaches the observed regime of strong non-axisymmetry, but does not by itself reproduce the full observed elongation.} \ts{Nevertheless, the comparison shows that a short nuclear outburst naturally drives a coherent, moderately inclined ($2^\circ$--$4^\circ$) and elongated ring-like configuration that bridges the gap between a nearly circular disc and the non-axisymmetric geometries inferred for the observed CMZ.}

The response also extends well beyond the $30$~pc feedback-coupling region. The outburst drives radial and vertical redistribution across the $\sim100$--200~pc CMZ, followed by contraction and re-flattening in the cooling-enabled models. \tsr{The radial oscillation occurs on a timescale comparable to the local epicyclic timescale, supporting an interpretation in which the central perturbation launches a dynamical response that is subsequently shaped by the orbital structure of the ring.} \ts{In our rotation curve ($v_{\rm circ}\simeq100$--$140~{\rm km\,s^{-1}}$), the orbital period $T_{\rm orb}=2\pi R/v_{\rm circ}$ ($\simeq4.4$--$6.6$~Myr across $R=100$--$150$~pc) and epicyclic period $T_\kappa=T_{\rm orb}/\sqrt{2}$ ($\simeq3.1$--$4.7$~Myr) scale linearly with radius. While the initial expansion is driven by the outward-propagating shock and pressure wave launched from the central $30$~pc injection zone, the subsequent re-contraction, damped radial rebound, and multi-Myr growth of the $m=2$ eccentric distortion operate on the local orbital and epicyclic timescales.} 

\ts{The persistence of the eccentric configuration is therefore not driven by heating alone. While thermal pressure governs the immediate puffing of the ring, the radial impulse from the outburst pushes gas onto non-circular orbits and breaks the approximate axisymmetry of the ring. After the energy injection ends, non-axisymmetric torques from the external $m=2$ potential, which now act more strongly on this expanded, elongated ring ($\Delta L_z/L_{\rm circ}\sim0.05$ per orbit; Appendix~\ref{app:potential}), together with internal torques from gas self-gravity and pressure gradients redistribute angular momentum across the ring. Because radiative cooling removes thermal energy rather than orbital angular momentum, the ring re-flattens vertically while retaining its eccentric configuration over several Myr.} Radiative cooling allows the displaced gas to re-concentrate into a coherent ring rather than remaining permanently dispersed. The feedback thus leaves a dynamical memory in the CMZ, \tsr{after the energy injection itself has ended} \ts{and supplementary tests initialized up to $R_{\rm ring,0}=200$~pc ($T_{\rm orb}\simeq8.8$~Myr) exhibit the same qualitative behavior with longer response timescales, whereas systematically exploring bloated CMZ radii ($R\sim200$--$500$~pc)---which also require accounting for the larger-scale Galactic bar and continuous inflow---is left for future work}.

The dependence on feedback parameters further indicates that the response is controlled more strongly by the duration and geometry of the forcing than by the nominal injected energy alone. Increasing the energy over the range explored here produces only a modest change in the late-time eccentricity, whereas extending the duration from $0.5$ to $2$~Myr produces a clearer increase in the final disturbance. Removing cooling leaves the gas substantially more diffuse and vertically extended, while the bipolar experiment gives a stronger eccentric response than the fiducial central injection. These results emphasize that the observed large-scale response depends not only on the total feedback-energy budget but also on how and over what timescale that energy is coupled to the gas.

\ts{The nominal energy injected by the fiducial AGN episode is substantially larger than the cumulative supernova energy expected over a comparable CMZ dynamical timescale (Appendix~\ref{app:agn_stellar_energy}). However, this comparison concerns the total energy budgets and does not directly measure the fraction of either energy source transferred to large-scale gas motion. The AGN energy is injected centrally, whereas stellar feedback is distributed throughout the CMZ. Thus, the two mechanisms differ not only in their energy input but also in their spatial distribution. Since our simulations do not include stellar feedback, their relative dynamical contributions cannot be established here.}

The longitudinal asymmetry is less persistent than the eccentricity. The simulated $A_\ell\simeq1.7$--1.9 corresponds to a maximum one-sided mass fraction of $f_+\simeq0.65$, below the $\sim70$--75\% positive-longitude fraction inferred for the dense CMZ \citep{sormani2018,Battersby2025}. Moreover, the preferred side changes with observer orientation. Similarly, the synthetic $\ell$--$v$ distributions broaden and develop additional structure after feedback, but the matched control produces qualitatively similar large-scale position--velocity structure. Thus neither the longitudinal imbalance nor the $\ell$--$v$ morphology provides as clean a diagnostic of the outburst as the persistence of the eccentric ring.

The distinction between local energy injection and global response is then central to our interpretation. A compact nuclear episode need not directly accelerate the entire CMZ to produce a large-scale morphological change. Instead, the perturbation is communicated through shocks, pressure forces, radial motions, gravity, and the subsequent orbital evolution of the ring. The resulting eccentric configuration can persist for several Myr even after the feedback episode has ended.

\subsection{Comparison with previous theoretical studies}
\label{subsec:discussion_comparison}

Our results complement rather than replace the established picture of bar-driven CMZ evolution. Large-scale simulations have shown that the Galactic bar transports gas from kiloparsec scales into the central region and can generate substantial radial and longitudinal structure through unsteady inflow and orbital evolution \citep{sormani2018,sormani2019,sormani2020,tress2020}. Recent work has also emphasized that the observed positive-longitude concentration can arise from asymmetric bar feeding, the stochastic distribution of massive clouds, or past feedback \citep{bally2026cmz}. Our simulations address a different question: once a CMZ-like ring has already formed, what additional dynamical imprint can a short episode of Sgr~A$^\star$ activity produce?

Previous Sgr~A$^\star$ feedback calculations have primarily followed energetic outflows from the GC to larger scales, including their interaction with nuclear gas and the formation of large-scale structures \citep{Zubovas2011,Zubo2012,Zubovas2015}. Our calculation instead starts with an established CMZ-like ring and follows its response on $\sim100$--200~pc scales. We therefore do not model the formation or long-term supply of the CMZ, but isolate the response of its existing gas reservoir to a finite nuclear perturbation. In this sense, the eccentric ring produced here represents a complementary dynamical imprint of Sgr~A$^\star$ activity rather than an alternative mechanism for forming the CMZ.

The adopted non-axisymmetric potential should be interpreted in the same controlled spirit. Our localized static $m=2$ perturbation is not a self-consistent model of the Galactic bar or of a possible nuclear bar. The direct bar comparison in Appendix~\ref{app:bar_comparison} shows that the adopted perturbation produces an eccentricity response of order $e\sim0.1$, while we tested that the large-scale bar produces a smaller response. The purpose of the perturbation is then to provide a controlled non-axisymmetric environment rather than to reproduce the full bar-driven evolution of the Milky Way.

The omission of stellar feedback should also not be interpreted as evidence that AGN feedback dominates the real CMZ. Stellar feedback is expected to remain important for turbulence, fragmentation, cloud formation, and internal gas motions \citep{sormani2019,sormani2020,tress2026rhea,feng2026simulation}. The adopted AGN episode provides a substantially larger centrally concentrated energy input than the estimated supernova mechanical-energy budget in our comparison, but this energetic difference alone does not establish relative dynamical importance. A direct comparison of stellar feedback alone and combined stellar-plus-AGN feedback is needed to address that question, which is left for future exploration.

\subsection{Limitations and future prospects}
\label{subsec:limitations}

The present calculations deliberately isolate the large-scale dynamical response to a short episode of AGN feedback, and several limitations follow from this choice. The gas is warm and lacks star formation, stellar feedback, magnetic fields, cosmic rays, and detailed chemical evolution. Consequently, the simulations do not reproduce the full multiphase cloud population, fragmentation, turbulence, or molecular-line emissivity of the CMZ. The Jeans-stability floor is also required during the feedback calculations, while the late cooling phase of the pre-feedback evolution approaches the resolution limit. The resulting morphology should then be interpreted on the resolved, global scales considered here rather than at the level of individual molecular clouds.

The Galactic potential is static and the initial gas distribution is deliberately smooth. So, the simulations do not follow the continuous inflow and evolving orbital structure produced by the Galactic bar, nor the formation of the CMZ from larger Galactic scales. The feedback prescription is likewise phenomenological, with a fixed coupling region and prescribed spatial distribution of thermal and kinetic energy. The bipolar calculation demonstrates that the angular distribution of the injection matters, but does not provide a self-consistent model of the accretion flow or wind/jet launching region. In addition, each model is a single realization, so small differences in eccentricity between runs should not be overinterpreted.

\ts{The adopted Galactic potential also omits explicit mass distributions for the nuclear stellar cluster (NSC) and nuclear stellar disc (NSD). The approximately spherical NSC is expected to contribute mainly to the central radial force with a relatively small influence on in-plane eccentricity of the CMZ. Similarly, the flattened but approximately axisymmetric NSD can modify the radial force and orbital structure, but does not introduce a strong non-axisymmetric perturbation. We therefore expect the contributions of these central components to the gas eccentricity to be considerably smaller than the estimated contribution of the Galactic bar, which is of order \(0.1\)--\(0.15\) in our adopted framework. This is a qualitative expectation rather than a quantitative measurement, since the NSD and NSC are not explicitly represented in the present potential. We are developing a more comprehensive Milky Way potential incorporating different Galactic components and updated prescriptions for the bar potential to examine their relative contributions in future work.}

These limitations also affect the observational comparisons. The synthetic $\ell$--$v$ maps trace projected gas mass rather than molecular-line emission, and the longitudinal asymmetry depends on the adopted observer direction. We therefore use these diagnostics to assess broad morphological and kinematic structure rather than to claim a unique match to the observed CMZ. The most useful next step is a model in which the established CMZ is evolved with a rotating Galactic bar, continuing inflow, star formation, and stellar feedback, while episodic Sgr~A$^\star$ activity is introduced as an additional driver. Such calculations would allow the persistence of the eccentric structure found here to be tested in a continuously fed, multiphase CMZ and would establish whether AGN feedback adds a measurable dynamical signature on top of the other processes already known to shape the GC. We leave this for future studies.


\section{Conclusion}
\label{sec:conclusion}

We have investigated whether a short episode of activity from Sgr~A$^\star$ can leave a measurable dynamical imprint on an already established CMZ-like gas ring. Using three-dimensional hydrodynamical simulations with \textsc{arepo}, we evolved a self-gravitating, cooling gas ring in a fixed Galactic potential and varied the strength, duration, geometry, and thermodynamic response of the nuclear feedback. Our main conclusions are:

\begin{enumerate}

\item The fiducial 1 Myr outburst with $\lambda_{\rm Edd}=\epsilon_{\rm f}=0.3$ drives the ring to $e\simeq0.63$--$0.65$, with the eccentric configuration developing several Myr after the end of the energy injection and remaining at $e\simeq0.6$ until the end of the simulated period. The corresponding no-feedback evolution reaches a lower transient eccentricity of $e\simeq0.4$ before declining. Thus, the nuclear outburst substantially enhances and prolongs the eccentric response of the evolved CMZ ring.

\item The feedback response extends well beyond the central coupling region and produces coherent radial and vertical redistribution of the ring. In the fiducial model, the characteristic radius expands from $\sim116$~pc to $\sim135$--$150$~pc before contracting, while the vertical extent increases to $z_{68}\sim40$--$46$~pc and subsequently decreases as the gas cools and re-concentrates toward the midplane. The radial oscillation occurs on a timescale comparable to the local epicyclic period, indicating that the ring retains a coherent dynamical response after the feedback episode has ended. Without cooling, the gas remains substantially more diffuse and vertically extended.

\item The response is controlled more strongly by the duration and geometry of the feedback episode than by its nominal injected energy alone. Increasing the feedback strength over the range explored produces only a modest increase in the late-time eccentricity, whereas extending the active phase from $0.5$ to $2$~Myr produces a substantially stronger and more persistent response. Bipolar injection also enhances the eccentricity relative to the fiducial central geometry, while sufficiently long ($5$--$10$~Myr) or extreme feedback episodes disrupt the coherent ring. These results show that the dynamical effect of nuclear activity depends not only on how much energy is injected, but also on how and for how long it is coupled to the gas.

\item The outburst also produces transient longitudinal asymmetry and changes the projected kinematics, but these signatures do not uniquely identify AGN activity. The positive-to-negative longitude mass ratio reaches $A_{\ell}\simeq1.7$--$1.9$, corresponding to $f_+\simeq0.63$--$0.66$, below the observed positive-longitude excess. The simulated ring is also somewhat rounder than the most elongated observational estimates. The synthetic $\ell$--$v$ distributions broaden and become more asymmetric after feedback, with additional curved structures extending over a wider range of line-of-sight velocity. Thus, eccentricity, coherent radial and vertical redistribution, longitudinal and $\ell$--$v$ morphology provide clearer signatures of the dynamical response.

\item These results complement rather than replace the established bar-driven picture of CMZ evolution. \tsr{The Galactic bar, gas inflow, self-gravity, cooling, and stellar feedback can build and maintain the CMZ, while our controlled experiment isolates the additional response produced when an Sgr~A$^\star$ outburst acts on an already assembled ring. The simulations hence do not identify AGN activity as the origin of the CMZ, but demonstrate} \ts{Starting from an already assembled CMZ ring, our controlled experiments isolate the additional dynamical response to an Sgr~A$^\star$ outburst, demonstrating} that a relatively short nuclear episode can substantially reshape its morphology and kinematics and leave a coherent eccentric configuration for several Myr.

\ts{\item Rather than being maintained by only thermal heating, the eccentric ring is sustained by non-axisymmetric torques from the external quadrupole, gas self-gravity, and pressure gradients, which redistribute angular momentum onto non-circular orbits that radiative cooling does not erase. This response scales with the local orbital timescale, and the radial evolution remains qualitatively similar for initial ring radii up to $200$~pc. Over a comparable orbital period, the nominal $1$~Myr AGN energy budget exceeds the cumulative supernova mechanical energy expected in the CMZ.}

\end{enumerate}

The present calculations are deliberately simplified and do not constitute a complete model of the CMZ. We use a static Galactic potential and a smooth initial gas distribution, and do not include star formation, stellar feedback, magnetic fields, cosmic rays, detailed chemistry, or a self-consistent rotating bar and bar-driven inflow. The feedback prescription is likewise phenomenological, and the projected observables depend on the assumed observer orientation and on comparing gas mass with molecular-line emission. Future models embedding the CMZ within a larger-scale Galactic gas disk—combining bar-driven inflow, multiphase gas physics, star formation and stellar feedback, and repeated Sgr~A$^\star$ episodes—will be needed to determine how these processes interact over longer timescales \ts{and larger spatial scales, as well as to establish the relative dynamical importance of AGN and stellar feedback}.

\section{Data Availability}

The IC generation script, AREPO compile-time configuration, and a video illustrating the simulation evolution
are available on Zenodo at \href{https://doi.org/10.5281/zenodo.23438499}
{https://doi.org/10.5281/zenodo.23438499}. Simulation products, parameter files, custom gravitational potential and AGN-feedback modules will be provided from the corresponding author upon reasonable request.

The Nobeyama 45-m telescope $^{12}$C$^{16}$O data used for comparison with simulated longitude--velocity distribution were obtained from T. Oka and collaborators (personal communication). The original survey is described in \citep{oka1998large}.

\begin{acknowledgments}

TSA thanks Kunal P. Mooley for guidance and discussions throughout this work. TSA acknowledges the use of the IIT Kanpur High Performance Computing facility for carrying out the numerical simulations and analysis. TSA also thanks Atul for helpful discussions. TSA is immensely grateful to Nisha for being supportive always. This work was supported by the Prime Minister's Research Fellowship (PMRF). SKK acknowledges support from the Department of Science and Technology's inspire faculty grant DST/SPAS/224/000401. \ts{We thank the anonymous referee for careful reading and constructive suggestions that significantly improved the clarity and presentation of this manuscript.}

\end{acknowledgments}

\software{\textsc{arepo} \citep{Wein2020}, 
          \textsc{agama} \citep{vasiliev2019agama},
          Astropy \citep{astropy2022},
          h5py \citep{collette2013python}}

\begin{contribution}
TSA performed the numerical simulations, analysis, and interpretation, and wrote the manuscript. SKK supervised the project and contributed to the interpretation and manuscript development.
\end{contribution}


\appendix


\section{External Potential, Circular Velocity, and Bar Strength}
\label{app:potential}

The external gravitational potential used in the simulations consists of a spherical background component, the central black hole Sgr~A$^\star$, and a non-axisymmetric nuclear perturbation. We describe here the individual contributions to the circular velocity and the dimensionless strength of the non-axisymmetric component.

\subsection{Spherical Background and Sgr A*}

The spherical background is defined through the enclosed mass
$
M_{\rm sph}(r)=
\begin{cases}
M_0\,r/R_{\rm sph}, & r\leq R_{\rm sph},\\
M_0, & r>R_{\rm sph},
\end{cases}
$
where $M_0=0.455$ in code units, corresponding to $4.55\times10^9\,M_\odot$, and $R_{\rm sph}=1$~kpc. A softening length $\epsilon_{\rm sph}=5$~pc is used in the analytic acceleration calculation. The radial acceleration from the spherical component is then
$
a_{\rm sph}(r)
=
-\frac{G M_{\rm sph}(r)}
{r^2+\epsilon_{\rm sph}^2}.
$

The central black hole is represented by a Plummer-softened point-mass potential,
$
\Phi_{\rm BH}(r)
=
-\frac{G M_{\rm BH}}
{\sqrt{r^2+\epsilon_{\rm BH}^2}},
$
which gives the radial acceleration
$
a_{\rm BH}(r)
=
-\frac{G M_{\rm BH}\,r}
{\left(r^2+\epsilon_{\rm BH}^2\right)^{3/2}}.
$
We adopt $M_{\rm BH}=4.3\times10^6\,{\rm M_\odot}$ and $\epsilon_{\rm BH}=10$~pc for the Sgr~A$^\star$ contribution to the adopted Galactic potential.

For an axisymmetric component, the circular velocity is defined by $v_c^2(R)=R\,|a_R(R)|$. Thus, the contributions from the spherical background and the central black hole are
$
v_{c,\rm sph}^2(R)
=
\frac{G M_{\rm sph}(R)R}
{R^2+\epsilon_{\rm sph}^2},
$
and
$
v_{c,\rm BH}^2(R)
=
\frac{G M_{\rm BH}R^2}
{\left(R^2+\epsilon_{\rm BH}^2\right)^{3/2}}.
$
The total axisymmetric circular velocity is then
$
v_{c,\rm axi}^2(R)
=
v_{c,\rm sph}^2(R)
+
v_{c,\rm BH}^2(R).
$

\subsection{Non-axisymmetric Nuclear Perturbation}

The non-axisymmetric component is represented by a localized $m=2$ perturbation on $\sim150$~pc scales. We use this as a simplified representation of the non-axisymmetric gravitational environment of the inner Galaxy, motivated in part by recent suggestions that the nuclear stellar disc may contain a bar-like non-axisymmetric component \citep{sormani2018,li2023nested,fiteni2026a}. We do not attempt to model the full time-dependent structure or pattern speed of the Galactic bar--nuclear-bar system. This component has potential of the form
$
\Phi_{\rm bar}(x,y)
=
-\epsilon_{\rm bar}V_{\rm bar}^2
\left(\frac{x^2-y^2}{R_{\rm bar}^2}\right)
\exp\left(-\frac{R^2}{R_{\rm bar}^2}\right),
$
where $R^2=x^2+y^2$. The adopted parameters are $\epsilon_{\rm bar}=0.15$, $R_{\rm bar}=150$~pc, and $V_{\rm bar}^2=1600~({\rm km\,s^{-1}})^2$.

This term introduces a localized $m=2$ perturbation to the otherwise axisymmetric Galactic potential and is used to represent the effect of a non-axisymmetric inner component on the CMZ. The corresponding tangential force can be written as $F_\phi(R,\phi)=-R^{-1}\partial\Phi_{\rm bar}/\partial\phi$, which gives
$
\left|F_\phi(R,\phi)\right|
=
2\epsilon_{\rm bar}V_{\rm bar}^2
\frac{R}{R_{\rm bar}^2}
\exp\left(-\frac{R^2}{R_{\rm bar}^2}\right)
\left|\sin 2\phi\right|.
$

\subsection{Bar Strength Parameter}

We quantify the relative strength of the non-axisymmetric perturbation using the torque parameter
$
Q_T(R)
=
\frac{\max_\phi |F_\phi(R,\phi)|}
{|F_{R,\rm axi}(R)|},
$
where $F_{R,\rm axi}$ is the radial force due to the axisymmetric background. Using $|F_{R,\rm axi}(R)|=v_{c,\rm axi}^2(R)/R$, the corresponding expression for the adopted perturbation becomes
$
Q_T(R)
=
\frac{
2\epsilon_{\rm bar}V_{\rm bar}^2
R^2
\exp\left(-R^2/R_{\rm bar}^2\right)
}
{
R_{\rm bar}^2v_{c,\rm axi}^2(R)
}.
$

\begin{figure}[ht!]
    \centering
    \includegraphics[width=\linewidth]{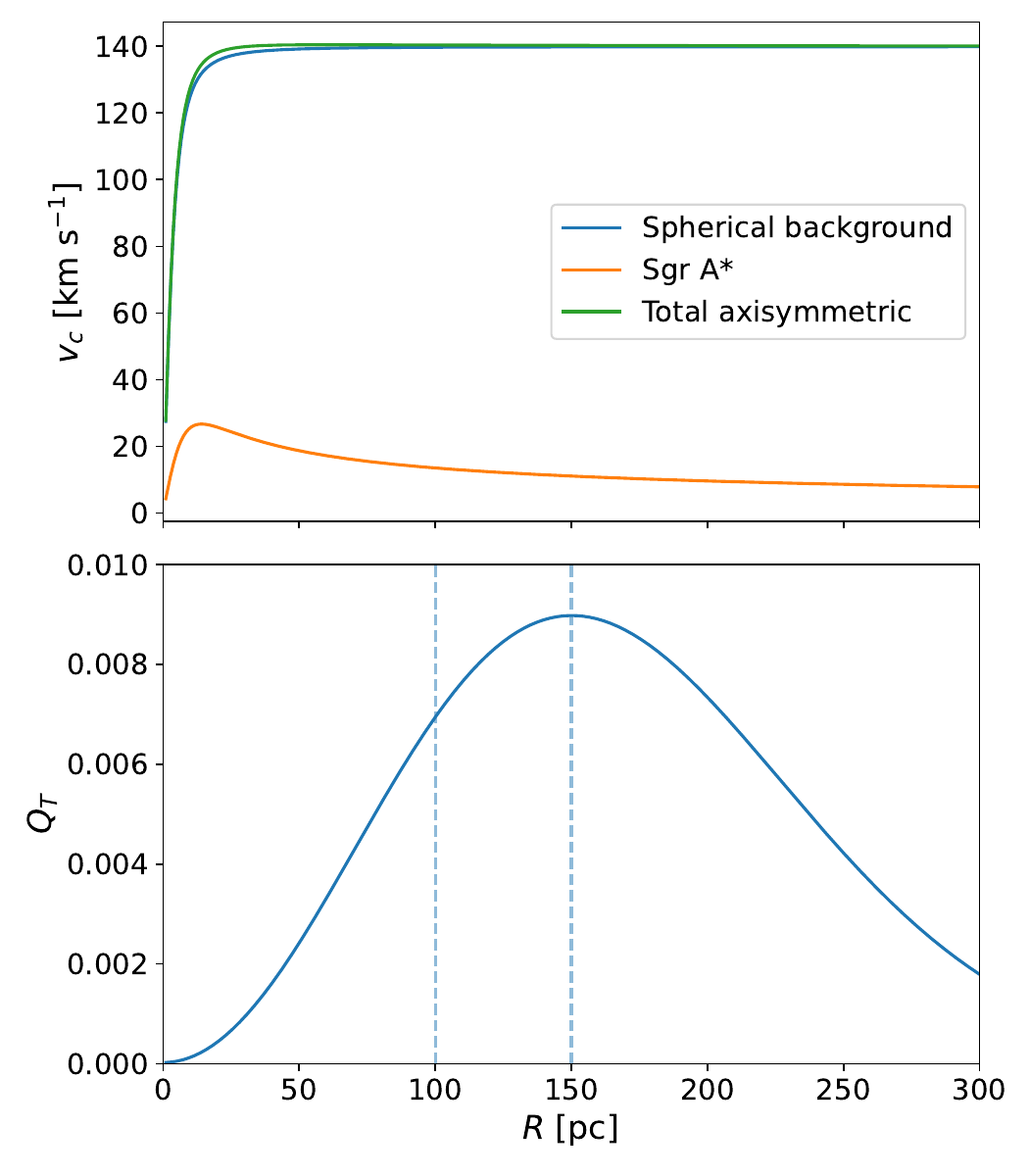}
    \caption{Circular-velocity decomposition and relative strength of the adopted external potential. The upper panel shows the contributions from the spherical background and Sgr~A$^\star$, together with the total axisymmetric circular velocity, $v_{c,\rm axi}$. The lower panel shows the torque parameter $Q_T$, defined as the maximum tangential force divided by the axisymmetric radial force. The vertical dashed lines indicate $R=100$~pc and $R=150$~pc.}
    \label{fig:vc_qt}
\end{figure}

For the adopted parameters, $Q_T\simeq0.007$ at $R=100$~pc and reaches a maximum of $\simeq0.009$ near $R=150$~pc. Thus, the imposed non-axisymmetric force remains below one percent of the axisymmetric radial force over the radial range relevant to the CMZ. Figure~\ref{fig:vc_qt} shows the resulting circular-velocity decomposition and the radial variation of $Q_T$. The upper panel shows the contributions from the spherical background and Sgr~A$^\star$, together with the total axisymmetric circular velocity. The lower panel shows the relative strength of the non-axisymmetric perturbation as a function of radius. The vertical dashed lines indicate $R=100$~pc and $R=150$~pc.

\ts{The corresponding maximum specific torque exerted by this static quadrupole on a gas parcel (fluid element or clump) is $|\tau_z|_{\max}(R) = R\,\max_\phi |F_\phi(R,\phi)| = 2\epsilon_{\rm bar}V_{\rm bar}^2(R/R_{\rm bar})^2\exp(-R^2/R_{\rm bar}^2)$, which reaches its peak at $R=R_{\rm bar}=150$~pc. At $R\simeq120$~pc, this gives $|F_\phi|_{\max}\simeq1.35~({\rm km\,s^{-1}})^2\,{\rm pc}^{-1}$ and $|\tau_z|_{\max}\simeq162~({\rm km\,s^{-1}})^2$. Comparing this peak torque with the circular specific angular momentum $L_{\rm circ}=Rv_{\rm circ}\simeq1.68\times10^4~{\rm pc\,km\,s^{-1}}$ over one orbital period ($T_{\rm orb}\simeq5.3$~Myr) yields an upper-limit estimate of $\Delta L_z/L_{\rm circ}\sim|\tau_z|_{\max}T_{\rm orb}/L_{\rm circ}\simeq0.05$ per orbit. This modest external torque is consistent with low pre-feedback eccentricity ($e\simeq0.1$--$0.15$). In the post-feedback phase, the outburst expands the ring toward $R\simeq145$--$150$~pc---where $|\tau_z|_{\max}$ peaks---while internal non-axisymmetric torques from the perturbed, self-gravitating gas further redistribute angular momentum.}

\subsection{Comparison with a Large-scale Galactic Bar}
\label{app:bar_comparison}

The simulations do not include the full large-scale Galactic bar or follow the transport of gas from kiloparsec scales into the CMZ. Instead, the adopted localized $m=2$ perturbation is intended to capture the non-axisymmetric gravitational influence relevant to the central few hundred parsecs. As a consistency check, we estimate the response of a $R\simeq100$~pc ring to the adopted perturbation.

For a weak quadrupolar perturbation, written as $\Phi_{\rm bar}(R,\phi)=\Phi_b(R)\cos 2\phi$, the linearized forced-epicycle response has radial displacement
$
R_1(R)
=
-\frac{
\displaystyle
\frac{d\Phi_b}{dR}
+
\frac{2\Omega}{\Omega-\Omega_p}
\frac{\Phi_b}{R}
}
{
\displaystyle
\kappa^2-4(\Omega-\Omega_p)^2
},
$
where $\Omega$ and $\kappa$ are the circular and epicyclic frequencies, respectively, and $\Omega_p$ is the pattern speed. For the adopted static perturbation, $\Omega_p=0$. At $R\simeq100$~pc, this gives a radial displacement of order $\sim1$~pc and a direct eccentricity of $e\simeq0.1$--$0.15$, consistent with the modest eccentricities of the relaxed pre-feedback configurations. The much larger eccentricities of $e\simeq0.6$--$0.7$ reached in the feedback runs hence cannot be attributed simply to the instantaneous forced response of the imposed quadrupole.

The adopted perturbation should consequently be interpreted as a simplified representation of an inner non-axisymmetric component rather than as the full Galactic bar. The large-scale bar can drive gas inflow and contribute to the long-term formation and evolution of the CMZ, whereas our simulations isolate the additional dynamical response to Sgr~A$^\star$ activity after a CMZ-like ring has already formed.

\section{Dependence on the Initial Ring Radius}
\label{app:ring_radius}

The fiducial simulations adopt an initial ring radius of $R_{\rm ring}=100$~pc. To examine the sensitivity of the subsequent radial evolution to this initial choice, we also performed otherwise identical calculations with $R_{\rm ring}=120$~pc, $150$~pc and \ts{$200$~pc}. These models are not used to define the fiducial feedback model and are included only as parameter-sensitivity tests.

\begin{figure}
    \centering
    \includegraphics[width=\linewidth]{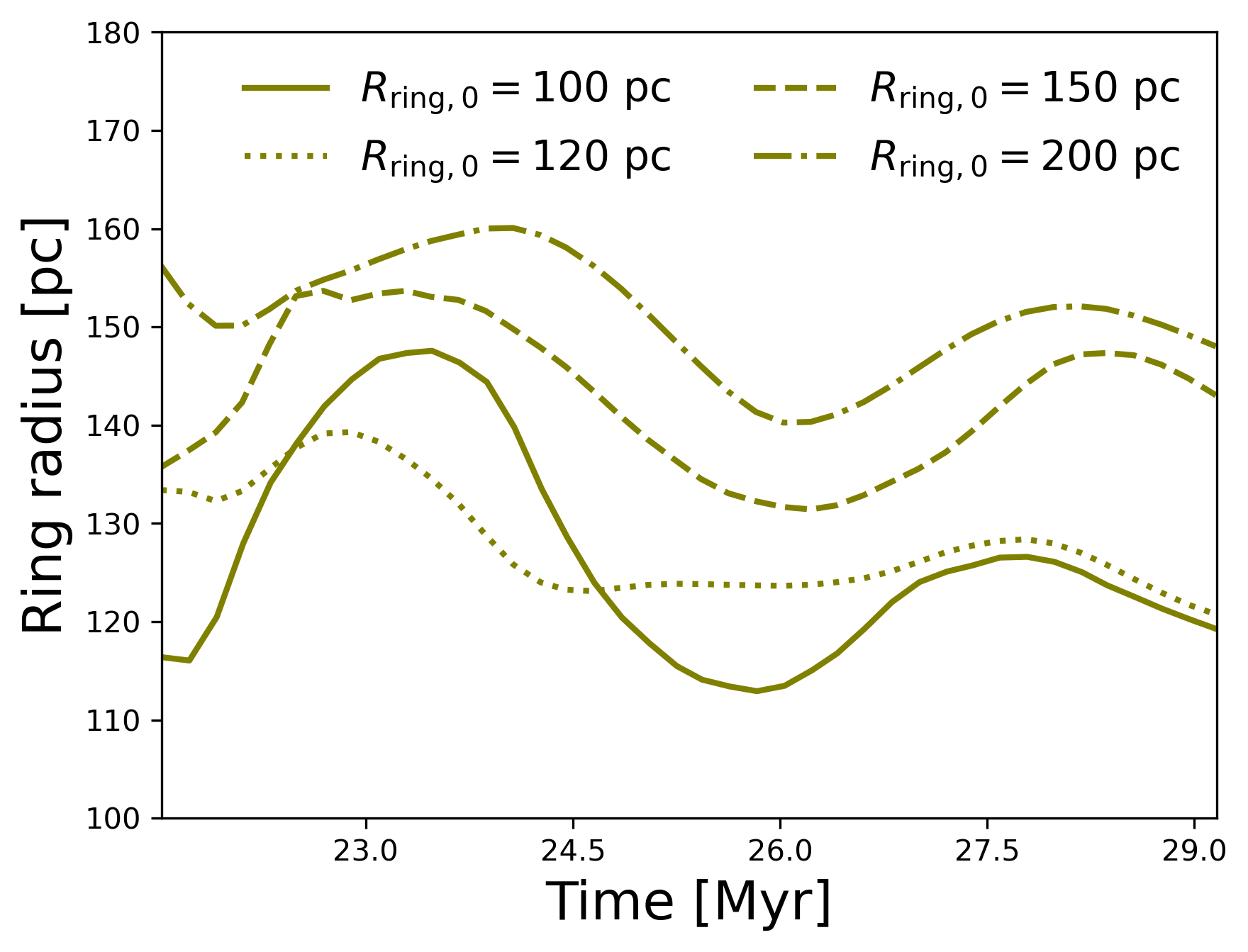}
    \caption{
    Evolution of the characteristic mass-weighted ring radius for simulations initialized with $R_{\rm ring}=100$, $120$, $150$ and \ts{$200$~pc}. The $100$~pc model is the fiducial initial condition, while the larger initial radii are included as parameter-sensitivity tests.
    }
    \label{fig:ring_radius_initial_comparison}
\end{figure}

Figure~\ref{fig:ring_radius_initial_comparison} shows the evolution of the characteristic mass-weighted ring radius for the three initial conditions using the $nP6$ feedback model. The $100$~pc model develops the largest radial excursion before contracting, whereas the $120$, $150$ \ts{and $200$}~pc models remain at systematically larger characteristic radii throughout much of the evolution. Despite these differences in absolute radius, all three calculations show a similar qualitative evolution, with an initial radial expansion followed by contraction and reorganization of the gas.

The comparison shows that the absolute radius of the evolved CMZ retains a dependence on the initial ring location, while the qualitative radial evolution is preserved across the tested range. We therefore retain the $R_{\rm ring}=100$~pc model as the fiducial initial condition for the main analysis.

\section{Gravitational Softening Tests}
\label{app:softening_tests}

We test the sensitivity of the fiducial $nP6$ model to the gravitational softening adopted for the gas cells and live black-hole particle. The $nP10$ and $nP11$ calculations use the same initial condition, feedback parameters, feedback duration, and cooling prescription as $nP6$, but reduce the common softening length from $2$~pc to $1$~pc and $0.5$~pc, respectively. The $1$~pc calculation reaches a peak eccentricity of $e=0.65$ at $23.7$~Myr, comparable to the fiducial $nP6$ peak of $e=0.63$ at $26.6$~Myr, while the $0.5$~pc calculation reaches $e=0.74$ at $24.9$~Myr. Thus, reducing the softening changes the timing of the eccentric response more than its peak amplitude.

\begin{figure}[ht!]
    \centering
    \includegraphics[width=\linewidth]{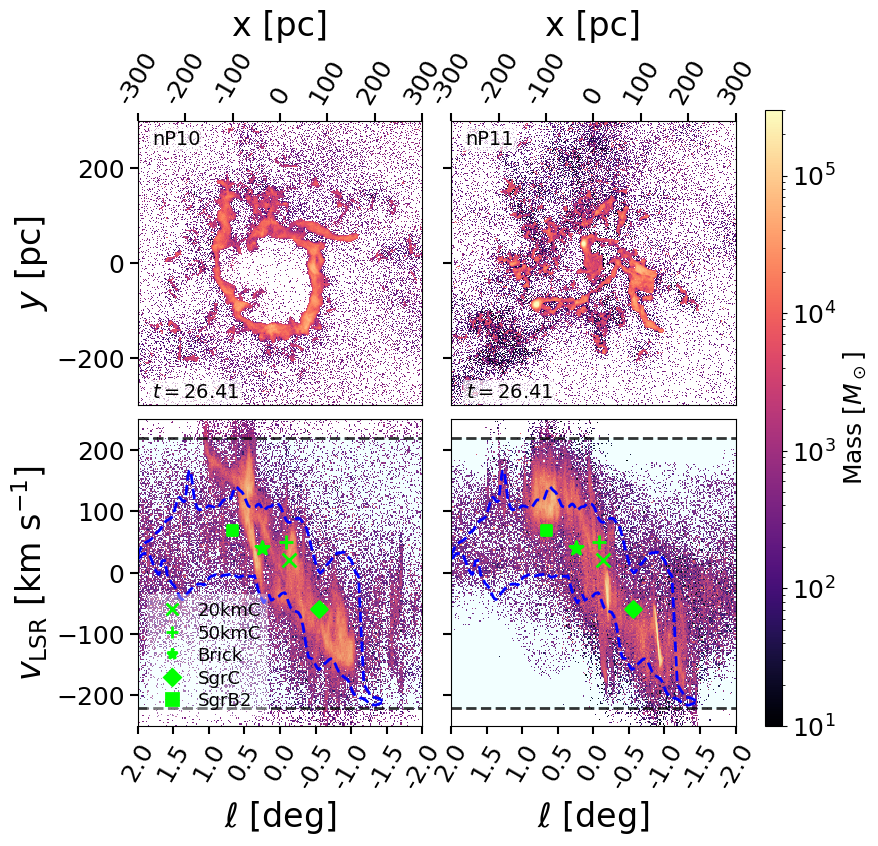}
    \caption{Gravitational-softening tests for the $nP10$ and $nP11$ calculations. The left and right columns show the $1$ and $0.5$~pc softening cases, respectively, with the face-on gas surface-density distributions in the upper panels and the corresponding synthetic $\ell$--$v$ distributions in the lower panels. The $1$~pc calculation retains a coherent CMZ-scale morphology, whereas the $0.5$~pc case develops stronger small-scale structure and loses the coherent ring morphology, indicating that it approaches the numerical resolution limit. The blue contours in the lower panels show the observational $^{12}$CO reference described in Section~\ref{subsec:nobeyama12co}.}
    \label{fig:softening_tests}
\end{figure}

Figure~\ref{fig:softening_tests} compares the face-on and longitude--velocity structures of the two softening tests. The $nP10$ calculation remains broadly consistent with the fiducial $nP6$ morphology, retaining a coherent ring-like structure and a similar overall $\ell$--$v$ distribution. In contrast, $nP11$ develops substantially stronger small-scale structure and loses the coherent ring morphology. The $0.5$~pc calculation then approaches the numerical resolution limit, whereas reducing the softening to $1$~pc does not substantially change the resolved CMZ-scale response. We consequently retain the $2$~pc softening used in $nP6$ for the principal calculations. The earlier exploratory feedback runs, which did not impose the \texttt{ENFORCE\_JEANS\_STABILITY\_OF\_CELLS} criterion, resulted in near-complete dispersal of the CMZ gas and are not considered further.

\section{Extended and Extreme AGN Feedback}
\label{app:long_feedback}

\begin{figure}[ht!]
    \centering
    \includegraphics[width=\linewidth]{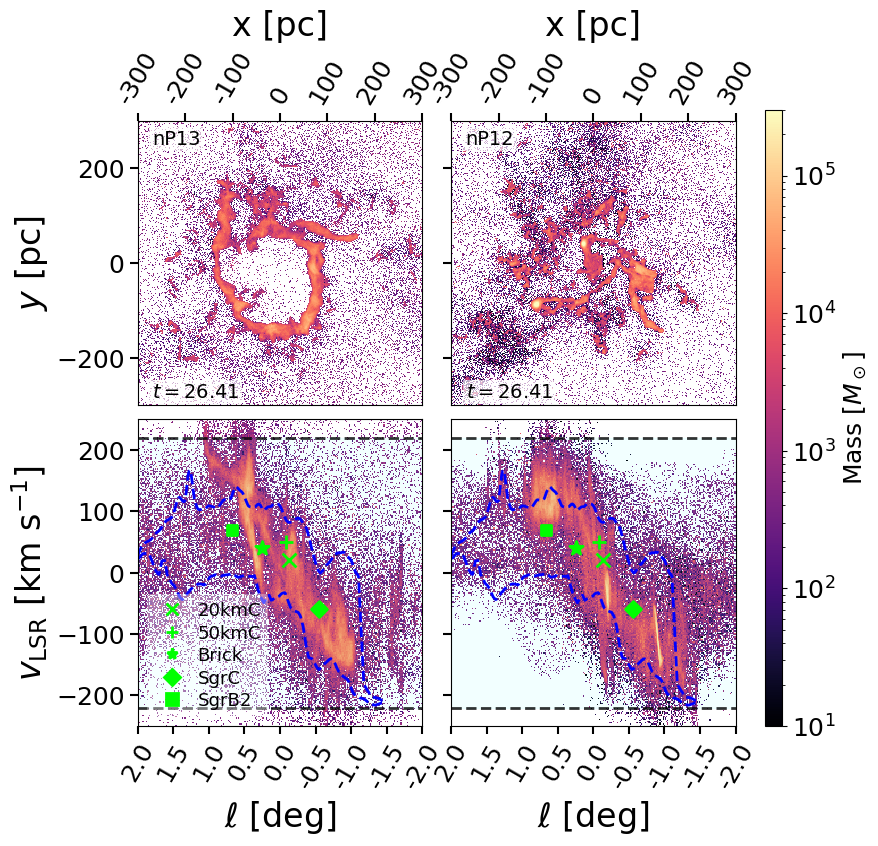}
    \caption{Extended and extreme AGN feedback tests. The left and right columns show the $nP13$ ($t_{\rm fb}=5$~Myr) and $nP12$ ($\lambda_{\rm Edd}=1$, $\epsilon_{\rm f}=1$, $t_{\rm fb}=1$~Myr) calculations, respectively. The upper panels show the face-on gas surface-density distributions and the lower panels show the corresponding synthetic $\ell$--$v_{\rm LSR}$ distributions. The prolonged $nP13$ forcing progressively redistributes and disperses the CMZ gas, while the extreme $nP12$ calculation produces substantially stronger disruption over its shorter feedback episode. The blue contours in the lower panels show the observational $^{12}$CO reference described in Section~\ref{subsec:nobeyama12co}.}
    \label{fig:long_feedback}
\end{figure}

We additionally explore $nP13$ ($t_{\rm fb}=5$~Myr) as a duration-sensitivity test and $nP12$ ($\lambda_{\rm Edd}=1$, $\epsilon_{\rm f}=1$, $t_{\rm fb}=1$~Myr) as an extreme feedback-strength test. The $nP13$ calculation extends the feedback forcing beyond the $1$--$2$~Myr episodes considered in the main parameter study, while $nP12$ tests the response to a substantially larger instantaneous feedback power. Figure~\ref{fig:long_feedback} shows the corresponding face-on and synthetic $\ell$--$v_{\rm LSR}$ structures. The prolonged $nP13$ forcing progressively redistributes and disperses the CMZ gas, with the coherent ring becoming increasingly stretched and disrupted. The $nP12$ calculation produces a substantially stronger response over its shorter feedback episode, strongly disrupting the initial ring and redistributing the gas over a broader region. An additional $10$~Myr calculation, $nP14$, follows the same qualitative trend of progressively stronger redistribution and loss of coherent ring structure as the forcing duration is increased, and is not shown separately because its morphology is qualitatively similar to the longer-duration evolution illustrated by $nP13$. These calculations therefore probe regimes beyond the principal feedback suite and are used only as sensitivity tests.

\section{Energetic Comparison of AGN Feedback and Supernova Feedback}
\label{app:agn_stellar_energy}

Stellar feedback provides a useful comparison for assessing the possible dynamical impact of an AGN episode in the CMZ. Our simulations do not include a stellar-feedback-only model and so cannot establish the relative dynamical importance of the two mechanisms. We instead compare their characteristic energy budgets and spatial distribution.

\subsection{Supernova Feedback}
The present-day CMZ star formation rate is estimated to be $\sim0.06$--$0.12~M_\odot\,{\rm yr}^{-1}$, with a commonly adopted value of $\mathrm{SFR}_{\rm CMZ}\simeq0.07~M_\odot\,{\rm yr}^{-1}$ \citep{longmore2013,barnes2017star}. For a standard stellar initial mass function, the expected core-collapse supernova rate is $\dot{N}_{\rm SN}\simeq\eta_{\rm SN}\,\mathrm{SFR}_{\rm CMZ}$, with $\eta_{\rm SN}\sim10^{-2}~{\rm SN}\,M_\odot^{-1}$. This gives $\dot{N}_{\rm SN}\sim7\times10^{-4}~{\rm yr}^{-1}$, or roughly one supernova every $1.4\times10^3$~yr. Taking $E_{\rm SN}\sim10^{51}$~erg per supernova gives $\dot{E}_{\rm SN}\sim2\times10^{40}~{\rm erg\,s^{-1}}$ and a cumulative energy of $E_{\rm SN,tot}\sim(3.5$--$4.2)\times10^{54}$~erg over $5$--$6$~Myr, approximately one CMZ orbital period. This is the total mechanical energy associated with the expected supernova population; the fraction retained by the dense CMZ gas can be substantially smaller because of radiative losses and the spatially distributed nature of stellar feedback.

\subsection{AGN Feedback}
The Eddington luminosity accretion rate for radiative efficiency $\eta$ is
$
\dot{M}_{\rm Edd}
=
\nicefrac{L_{\rm Edd}}{\eta c^2}
\simeq
2.2\times10^{-8}
\left(\nicefrac{\eta}{0.1}\right)^{-1}
\left(\frac{M_{\rm BH}}{\mathrm{M_\odot}}\right)
\,\mathrm{M_\odot\,yr^{-1}}.
$
For $M_{\rm BH}=4.3\times10^6\,M_\odot$ and $\eta=0.1$, this gives $\dot{M}_{\rm Edd}\simeq0.09~M_\odot\,{\rm yr}^{-1}$. The present radiative output of Sgr~A$^\star$ is only $\sim10^{-9}L_{\rm Edd}$, with an inferred accretion rate of $\sim2\times10^{-7}~M_\odot\,{\rm yr}^{-1}$ \citep{Quataert1999,Marrone2007}.

In our feedback prescription, $L_{\rm feed}=\epsilon_{\rm f}\lambda_{\rm Edd}L_{\rm Edd}$. For the fiducial parameters $\lambda_{\rm Edd}=0.3$ and $\epsilon_{\rm f}=0.3$, this gives $L_{\rm feed}\simeq5\times10^{43}~{\rm erg\,s^{-1}}$. Over the $1$~Myr fiducial episode, the nominal injected energy is $E_{\rm AGN}\simeq1.6\times10^{57}$~erg, divided equally between thermal and kinetic channels, giving $E_{\rm AGN,th}\simeq8\times10^{56}$~erg in the thermal channel.

\subsection{Relative Energy Scale}

The thermal AGN energy is therefore $
   \frac{E_{\rm AGN,th}}{E_{\rm SN,tot}}
    \sim
    \frac{8\times10^{56}}
         {(3.5-4.2)\times10^{54}}
    \sim 190\mbox{--}230$
times the cumulative supernova energy expected over $5$--$6$~Myr, while the total injected AGN energy is larger by a factor of $\sim4$--$5\times10^2$. These are comparisons of integrated energy budgets and do not imply that the same fraction of either reservoir is transferred to large-scale CMZ motion. The spatial distribution is also different: supernova feedback is distributed throughout the star-forming CMZ, whereas the AGN energy in our simulations is injected centrally around Sgr~A$^\star$ and therefore acts as a spatially concentrated perturbation to the ring.

This comparison does not establish that stellar feedback is dynamically unimportant. Determining the relative contribution of the two mechanisms requires simulations with stellar feedback alone and with combined stellar and AGN feedback. The present calculation instead shows that a Myr-scale AGN episode can provide a substantially larger centrally concentrated energy input than the cumulative supernova energy expected over a comparable CMZ dynamical timescale.

\bibliography{paper}{}
\bibliographystyle{aasjournalv7}

\end{document}